\documentclass[10pt,a4paper]{article}
\input{a4-margins}
\usepackage[T1]{fontenc}
\usepackage{lmodern,textcomp}
\usepackage{amsmath,amssymb,graphicx,booktabs,tabularx}
\usepackage{float,placeins,parskip,caption}
\usepackage[ngerman,english]{babel}
\usepackage[numbers,sort&compress]{natbib}
\usepackage{xurl}
\usepackage[hidelinks]{hyperref}
\providecommand{\bibcommenthead}{}
\hypersetup{pdftitle={Emergency Silent Engines -- A Design Study of Fully Autonomous Computing for Fire Services, Emergency Medical Services, and Civil Protection},pdfsubject={A Design Study of Fully Autonomous Computing for Fire Services, Emergency Medical Services, and Civil Protection},pdfkeywords={artificial intelligence, full automation, civil protection},pdfauthor={Fabian Broszio and Maximillian Schillinger}}
\newcolumntype{L}[1]{>{\raggedright\arraybackslash}p{#1}}
\newcolumntype{Y}{>{\raggedright\arraybackslash}X}
\renewcommand{\bibfont}{\fontsize{9.5pt}{11.35pt}\selectfont}
\addto\captionsenglish{}
\addto\captionsngerman{}
\begin{document}
\title{\textbf{Emergency Silent Engines}\\[5pt]
  \Large A Design Study of Fully Autonomous Computing\\
  for Fire Services, Emergency Medical Services,\\
  and Civil Protection}
\author{Fabian Broszio \quad and \quad Maximillian Schillinger}
\date{}
\maketitle
\pdfbookmark[0]{English}{edition-en}
\vspace{-1.6em}
\begin{abstract}
\noindent
When emergency crews lose access to a data centre, restoring the connection may be enough. If the centre itself fails, crews may need a local copy of its services and records. We examine these two failure modes for fire services, emergency medical services and civil protection. Our proposed Emergency Silent Engine combines a multiagent system that can run on fixed servers with a mobile data centre that can take over at the scene. A coordinating agent reconciles reports and delegates work. Separate services confirm assignments and control the release of software changes developed by other agents. Using a synthetic incident, we identify the confirmed assignments and pending requests that must survive a restart. We compare a dedicated vehicle, a command vehicle with onboard or towed computing, and a truck or container module with fixed and portable alternatives. In a hypothetical deployment, mobilisation, travel, setup and delivery of a verified report take 57 of the 60 minutes available. To isolate the benefit of computing on site, we ask whether the mobile server alone could deliver a correct, current report on time if every option had the same data. This design study draws on project records, simulations and engineering calculations. No vehicle was built or tested.
\end{abstract}
\begin{center}
\small
\href{mailto:fabian.broszio@fu-berlin.de}{fabian.broszio@fu-berlin.de}
\quad
\href{mailto:mschillinger@rettungsdienst-msh.de}{mschillinger@rettungsdienst-msh.de}
\end{center}

\section{Introduction}\label{sec:intro}

This paper examines the \emph{Emergency Silent Engine} (ESE), a proposed system for fire services, emergency medical services (EMS) and civil protection agencies. It combines AI software for coordinating emergency response with a mobile data centre. The software could normally run at a station. If crews lose access to the station server, a vehicle with its own power supply and local radio network could provide the same service at the scene.

Consider a hypothetical ambulance crew arriving at a hospital. The crew reports its arrival to dispatch by radio. Dispatch still needs to know whether hospital staff have taken over care of the patient. If dispatch asks by radio, the crew can reply without typing. The ESE could transcribe the radio reply. A large language model (LLM) could then match both radio transcripts and text messages to the relevant transport order. The handover would be marked as complete only after explicit confirmation. Crews who missed the radio call could then read the update in the incident log or ask the ESE to read it aloud.

\subsection{Research questions}

\begin{enumerate}
\item \textbf{Autonomy.} Can the system complete a delegated assignment through handover and develop, test and release a missing software function without unplanned intervention?
\item \textbf{Recovery.} After an involuntary interruption, can it restore an approved release and the last acknowledged records, then use them to finish a field task?
\item \textbf{Mobility.} When would moving the service let crews meet a deadline they would miss with the station, a separately powered replica and a portable fallback?
\end{enumerate}

We define full automation at the level of a delegated task. For example, a volunteer accepting a shift is part of the task. A technician repairing a roster by hand after a software failure is an unplanned intervention. Qualified crews transport and set up the equipment. The responsible organisation sets the mandate and can stop the service.

\section{Evidence and operational requirements}\label{sec:related}

\subsection{What crews can already do without a mobile server}

Computing near the user can reduce dependence on a distant service~\cite{NISTFog}. In a seven-hour blackout exercise near Paderborn, 125 volunteers tested smartphone messaging in three mock villages~\cite{Alvarez}. CRIMP used encounters between smartphones and portable information boxes to build a local crisis map. ODK Collect lets field teams complete forms offline and submit them later~\cite{CRIMP,ODK}. These capabilities set a practical baseline for the proposed system.

Communications can also be restored independently of computing. During the 2021 floods in Ahrweiler, satellite terminals provided internet access where terrestrial links had failed~\cite{RLPFloodComms}. In Bernau bei Berlin, a power and water outage on 9 December 2026 prompted the city to direct residents unable to call for help to two fire stations. The hospital continued caring for existing patients on backup supplies while temporarily diverting new emergency arrivals~\cite{BernauUpdates,BernauRBB}. In the ambulance example, dispatch can acknowledge the report before the hospital confirms handover. We therefore record these events separately.

\subsection{Selecting useful applications}\label{sec:evidence0}

From the 123 hazards in the project archive, we selected 112 for which effects in Germany were plausible and we could identify an application for at least one service~\cite{ProjectArchive}. Table~\ref{tab:hazards} gives six examples. A scripted exercise in the LLM simulator explores ambulance coordination after a train derailment with multiple casualties. A coordinating AI agent, which we call the Mastermind, combines the assessments of three specialist agents for incident command. They represent the EMS operations lead (OrgL), the lead emergency physician (LNA) and fire command.

\begin{table}[htbp]\centering\small
\caption{Operational questions and proposed software functions. The selection does not rank risks.}\label{tab:hazards}
\renewcommand{\arraystretch}{1.13}
\begin{tabularx}{\linewidth}{@{}L{.246\linewidth}Y@{}}
\toprule
\textbf{Hazard} & \textbf{Operational question and tool}\\
\midrule
Road crash with multiple casualties & Which patient handovers has the hospital confirmed? Link each patient ID to a transport and a receiving team.\\
\addlinespace
Train derailment with multiple casualties & How many more ambulances are needed? The Mastermind compares demand with fleet availability for the OrgL.\\
\addlinespace
Power outage & Is there enough fuel to sustain the generator? Flag stale readings and request a fresh measurement.\\
\addlinespace
Staff shortage & Who can take over? Check the duty roster against credentials, rest and availability.\\
\addlinespace
Wildfire & Which sector still needs water? Link requests to the movements of water tenders.\\
\addlinespace
Extreme rainfall & Is the requested pump available? Track its location, current task and release.\\
\bottomrule
\end{tabularx}

\end{table}

In the scripted derailment scenario, only one of four requested ambulances is free. The exercise plan assigns it to the staging area. Closing the request at that point could hide the shortfall of three ambulances from the OrgL. Incident commanders also need to know when to follow up. After a road crash, each handover stays open until the hospital confirms it. At a wildfire, a water request stays open until the sector lead confirms delivery. Current records help prevent double bookings. When a relief worker accepts a shift, a competing request stays open. A pump remains unavailable until released. During a power outage, the software flags stale fuel readings so that logistics staff can check the tank before planning deliveries. The simulator tests whether a late reply resumes only the affected task. The derailment exercise uses preset fleet data and a scripted model reply. Onboard performance and in-service software releases remain untested.

\section{Software architecture and agent framework}\label{sec:arch}

\begin{figure}[H]
\centering
\includegraphics[width=.79\linewidth]{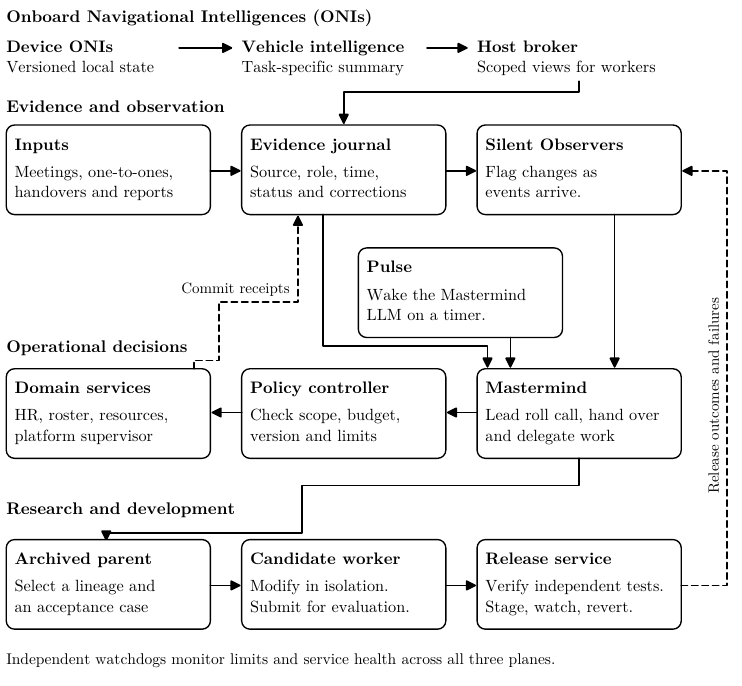}
\caption{The Mastermind coordinates work on the local node.}\label{fig:mastermind}
\par\medskip
\includegraphics[width=.95\linewidth]{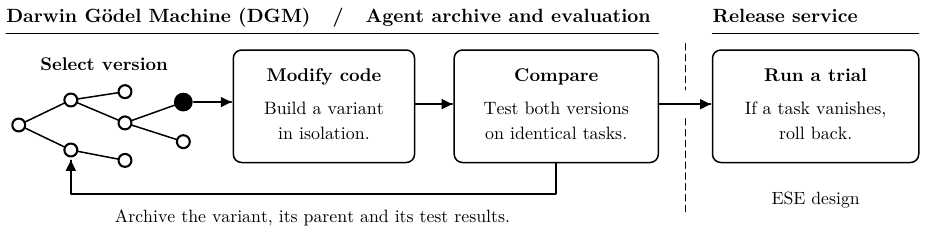}
\caption{As in the DGM, an archived agent serves as the starting point for new variants. The release service authorises trials. Withdrawn variants remain in the archive.}\label{fig:dgm-cycle}
\end{figure}

How does a report that an ambulance is free lead to an assignment? The software logs the report in a shared journal. The Mastermind proposes sending the ambulance to the staging area. To prevent double bookings, the responsible service checks availability again before assigning it (Fig.~\ref{fig:mastermind}).

The Darwin Gödel Machine (DGM) is an AI system that edits its own code and tests for improvement on programming tasks~\cite{DGMConference}. We adapt this approach to test changes outside live operations (Fig.~\ref{fig:dgm-cycle}).

\subsection{How the Mastermind receives and reviews evidence}\label{sec:arch1}

The Mastermind coordinates the specialist agents. It divides a goal into tasks, assigns each to a specialist and tracks the result until a receipt arrives, an exception arises or the deadline passes. Adapters feed dispatch messages, equipment readings and staffing reports into an evidence journal. Each observation carries its source, location or asset, observation and receipt times, validity and status. The journal links corrections to earlier entries and provides separate views of incidents, resources, personnel and software~\cite{ProjectArchive}.

Device agents called Onboard Navigational Intelligences (ONIs) supply versioned observations. The vehicle service keeps the detailed log. A host broker gives each specialist access to the fields its task permits. A worker checking ambulance availability can request a missing field from a registered source. A current reply reopens only the affected report. A stale reply leaves the question open. The simulator exercises this exchange with synthetic records~\cite{ProjectArchive}.

Participants record operational decisions, commitments and open questions from meetings, one-to-one conversations and shift handovers within their authority. They can submit agreed points, import minutes or review a summary of an authorised transcript. Each entry identifies the reporter, role, time, affected task and person authorised to confirm it. If a supervisor suggests a spare crew may be available, the Mastermind asks its lead for confirmation. A correction alerts those relying on the report. Confidential explanations stay with the responsible service.

The Mastermind uses a loop common to autonomous LLM agents. The agent framework calls the language model, executes permitted actions and returns the results on the next call~\cite{AgentLoop}. The model cannot initiate a call itself. Silent Observers trigger immediate calls for urgent changes. They also detect duplicates, missing receipts and expired evidence. If reports stop, the system checks source health, local conditions and attendance separately.

We call the recurring signal from an external timer the \emph{Pulse}. It triggers a model call even without new messages, so the Mastermind can check authorised journal entries and request overdue reports. Multiple signals during a review trigger one follow-up check.

\subsection{From a warning to a delegated action}\label{sec:arch0}

For example, a river-level warning may prompt the Mastermind to check a pumping station's latest report. Flooding on a specific road requires separate evidence. For each proposed tool, the Mastermind records the hazard identifier, local observation, affected resource, decision owner, available inputs, permitted output, deadline and an acceptance test. We propose using our catalogue of 112 hazards to link incident reports to suitable tools. Mapping the entries to the UNDRR--ISC hazard profiles~\cite{HazardProfiles} would help teams compare reports that use different terms. For instance, several hazards could share a tool for tracking backup power and fuel supplies. The Mastermind tries released tools first, then alternative configurations. Only an unmet need with a testable outcome enters development~\cite{ProjectArchive}.

Each specialist works from current procedures and must pass cases set by its professional lead, even when several roles share one model. Fire and EMS agents check vehicle readiness, crew qualifications and outstanding handovers. The medical agent retrieves protocols and refers clinical questions to a clinician. The psychology and crisis intervention agent routes support requests confidentially. Other agents design training drills, assess coverage and cost, or reproduce software defects. The Mastermind compares reports against the same shift revision and refers conflicting advice to the responsible officer.

Before any external action, an independent controller checks purpose, object, permissions, expiry, budget and expected record version. Only the authoritative service can commit a change. Its receipt contains the action identifier, new version and outcome. If the response is lost, the controller looks up that identifier before retrying.

\subsection{Enrolment, duty planning and roll call}\label{sec:arch2}

The personnel service records eligibility, availability and attendance separately. Invitees can accept, correct or decline a specified role and time through an accessible local interface. The service checks employee records or verifies a volunteer's identity and qualifications. It can then issue a temporary account and collect acknowledgement of the briefing. The roster receives the role, eligible interval and necessary restrictions. Withdrawal or credential expiry triggers replanning.

The planner checks coverage, qualifications, availability, overlapping duties, travel, rest and handover requirements. Among feasible plans it prioritises filling gaps, then minimising disruption and uneven workloads. A delegated change can proceed automatically once any required acceptance arrives. If no allocation qualifies, the duty officer sees the uncovered role, interval and blocking constraints. Germany's FwDV~100 illustrates how command responsibilities can be divided. Command decisions remain with the incident commander. The record distinguishes message receipt, assignment acceptance, handover and command~\cite{FwDV100,ProjectArchive}.

The Leverkusen fire service describes a morning muster with duty allocation and vehicle takeover~\cite{LeverkusenWatch}. We propose that the Mastermind convene and lead roll call (\emph{Dienstantreten}). It records each person's check-in, asks the outgoing watch for open incidents and equipment restrictions, and reads back tasks, owners and deadlines. For example, if a spare pump awaits inspection, the handover stays open until the incoming equipment officer accepts the task. The pump remains unavailable until the inspection result is confirmed.

\newpage
\subsection{Two requests for the same relief worker}\label{sec:arch3}

Our synthetic incident log describes a flood and a simultaneous communications outage. The fire service and the ambulance service need cover at the same time. Both want to assign the same volunteer. The fire crew has lost access to the shared duty roster. Their device saves the request. The shift still appears as vacant because nobody has agreed to cover it yet.

The ambulance service still has access to the roster. The volunteer accepts the ambulance shift. After checking qualifications and rest periods, the software assigns the volunteer to that shift. The crew confirms the handover. When the connection returns, the fire crew learns that the volunteer is already booked and that they still need to find cover.

When a connection is restored, the same confirmation may arrive twice. The software must recognise that only one handover took place and keep it marked as complete.

\section{Software evolution and service recovery}\label{sec:dgm}

How could the system fix an error in its own handling of duplicate confirmations? Our design draws on the Darwin Gödel Machine (DGM) of Zhang and colleagues~\cite{DGMConference}. The DGM selects a coding agent from an archive. The agent examines its test logs and modifies its own code, for example by improving its file editor. The language model weights remain fixed.

The DGM evaluates the new agent on programming tasks. Variants that compile and retain the ability to edit code enter the archive with their scores. A change that initially scores poorly may still help a later variant solve a task. The archive therefore supports several lines of development. We adopt this principle and separate testing from approval for operational use (Fig.~\ref{fig:dgm-cycle}).

\subsection{Independent testing, release and rollback}

In a separate branch of the exercise, we introduce a fault that reopens a handover on duplicate confirmation. An observer records the sequence without personal identifiers. The Mastermind selects a starting version, sets the goal and computing budget and assigns the repair to a development agent.

An independent evaluator gives the original version, the proposed fix and a fixed set of rules the same budget on unseen cases. Tests vary the order and number of receipts and include simultaneous updates. The fix should recognise duplicates while keeping genuinely pending handovers visible.

Suppose the fix passes. The release service verifies the signature, test results and permissions, then activates the fix in a test environment and keeps the previous version ready. A pending handover now disappears. The monitor raises the alarm. The service restores the previous version, checks its integrity, verifies that the handover is visible again and archives the failed variant.

\subsection{Resuming work after a power cut}

What if the power fails just after the handover? An old roster could show the volunteer as available even though they are already on duty with the ambulance service. Crews need to know which tasks they have already completed and which still need attention.

The computer keeps two separate records. A list identifies the approved software version, the AI model and the settings to use. A backup holds confirmed reports and outstanding tasks. On restart, the computer checks the list to see which version it may run, then loads the saved records. In our example, a current roster must show the completed ambulance handover and the unfilled fire shift. A device unable to verify the latest revision must display the age of its copy and leave conflicting requests pending.

We propose comparing three ways to decide when to save a backup, each with the same storage and energy limits (Section~\ref{sec:dgm1}). Even under heavy load or if the development environment fails, crews must still be able to consult the incident log and attendance list and stop the system. An independent monitor can limit processing, pause tests, save data and shut the computer down. If an authorised operator has ordered a shutdown, the service must stay off when power returns.

\newpage
\subsection{Public mandate and audit}

Assigning a volunteer to one service can leave another short of staff. Those affected need to know who is accountable and who can change a faulty rule. We propose that a democratically accountable public body select the model and agent framework for a fixed term. It sets objectives, powers and evaluation criteria and can revise or withdraw the mandate. Within that mandate, the release service may deploy a tested fix automatically. Access to another personnel database requires fresh approval.

An independent service logs the current mandate, approvals, versions, tool calls, tests and receipts, appending corrections as new entries. We adapt a method used to audit digital certificates~\cite{RFC9162}. Each entry has a digital fingerprint, or hash. The service combines pairs of hashes into new hashes until only one remains. This structure is a \emph{Merkle tree}. The final \emph{root hash} represents the entire log at that point. Changing a recorded commitment would produce a different root hash.

The service signs the root hash and entry count. Independent auditors compare signed records and check that the handover was included and that later records preserve earlier entries unchanged. They reconcile the log with reports from the services. Sensitive records stay with their custodians.

\FloatBarrier\section{Physical architectures and deployment}\label{sec:vehicles}

During an incident, the location of the server can determine which records crews can access. If crews lose contact with the station server, they can see only the last roster saved on their devices. A computer at the scene could continue to serve them using local data. It needs power, cooling and a link to their devices.

We consider running the same software and data at a station, at a separate backup site and on three types of mobile platform. For the command vehicle, we compare two variants, with the server on board or in a trailer. All crews have local documents and a radio fallback. We compare space requirements and propose measuring the time from arrival to the first valid acknowledgement. The first four cases in Table~\ref{tab:modes} adapt the DDIL framework (\emph{denied, degraded, intermittent, limited}) to emergency services~\cite{DDIL}.

\begin{table}[!htbp]\centering\small
\caption{Services to preserve during a disruption. Test each constraint independently.}\label{tab:modes}
\renewcommand{\arraystretch}{1.09}
\begin{tabularx}{\linewidth}{@{}L{.22\linewidth}Y Y@{}}
\toprule
\textbf{Condition} & \textbf{Service to preserve} & \textbf{Limit on automation}\\
\midrule
Station unreachable & Show local maps, reports and the last confirmed roster. & Show the age of the copy. Defer changes if the responsible service is offline.\\
\addlinespace
Delayed reports & Display the last ambulance status and the time it was reported. & Confirm availability before assigning the ambulance again.\\
\addlinespace
Intermittent link & Save the handover locally and transmit it when the link returns. & Keep it pending until acknowledged. Count repeated messages only once.\\
\addlinespace
Limited bandwidth & Send location, assistance needed and acknowledgements first. & Defer image and video analysis and flag missing attachments.\\
\addlinespace
Server overloaded & Keep the incident log, check-in, receipts and stop control available. & Pause development. Use fixed forms if inference is too slow.\\
\addlinespace
Power transfer & Save acknowledged work separately from pending requests. & Reduce load and shut down in order if reserves run low.\\
\bottomrule
\end{tabularx}
\end{table}

\subsection{The Emergency Silent Engine as a mobile data centre (A)}\label{sec:varianten0}

Servers at one station or across a district can fail together if they share a power supply. We propose the \emph{Emergency Silent Engine} as a mobile backup data centre. In Concept~A, we propose powering the server and cooling from a 400~V supply at the station or a trailer-mounted generator in the field. We examine whether batteries could keep the server running long enough to save records and shut down (Section~\ref{sec:energie4}). With a current copy of incident data, crews could consult the roster and record handovers over the local radio network. The vehicle could stay in place when the command post moves if crews remain connected.

\begin{figure}[H]
\centering
\includegraphics[width=.68\linewidth]{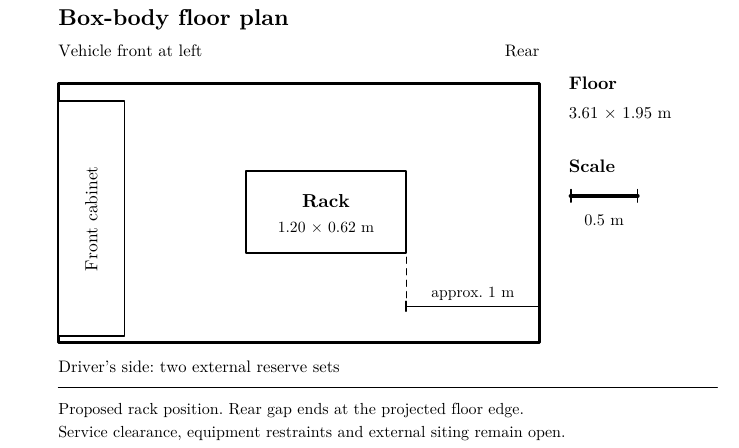}\par\smallskip
\includegraphics[width=.88\linewidth]{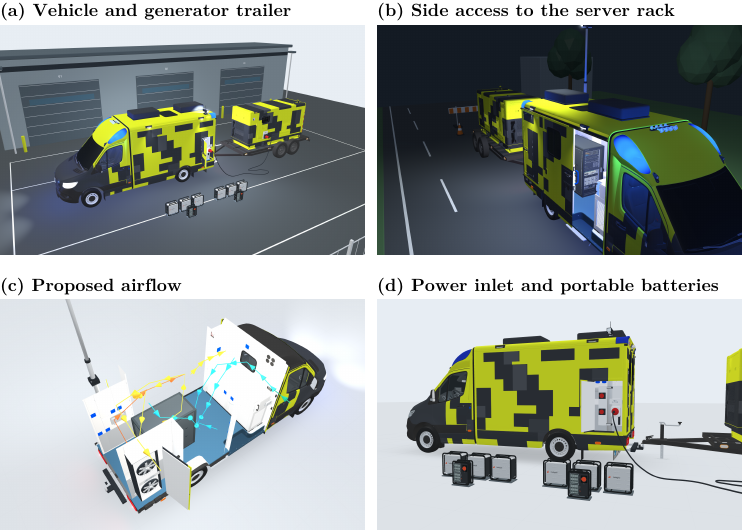}
\caption{Concept A. The floor plan shows the proposed rack position. The four views show (a) the generator trailer, (b) side access to the rack, (c) the proposed airflow and (d) two battery sets at the power inlet. Section~\ref{sec:energie4} estimates battery demand for IT and cooling separately.}
\label{fig:concept-a}\label{fig:model-views}
\end{figure}

In our 3D model of the box body (revision 04), the projected floor is about 1.95~m wide and 3.61~m long. A cabinet measuring about 1.76 by 0.50~m stands at the front. The longitudinal rack occupies 0.615 by 1.202~m. Moving it forward by 0.28~m would increase the rear gap from 0.72 to about 1~m (Fig.~\ref{fig:concept-a})~\cite{ProjectArchive}.

The Supermicro AS-8126GS-NB3RT chassis is 0.950~m deep, leaving 0.252~m inside the rack for rails, connectors, airflow and structure~\cite{SupermicroAMD}. After this move, the gap would exceed the chassis depth by about 5~cm. A full-size trial with a weighted drawer can establish where a technician can stand to withdraw the server and set it down with the doors open. Before transport, check gross mass, axle loads and payload restraints. Outside, allow two areas of 0.8 by 1.5~m each for batteries on the driver's side, plus space for the generator trailer, drawbar, cables and crew access.

\FloatBarrier\subsection{Command vehicles and separate modules}\label{sec:varianten1}\label{sec:varianten3}

\begin{figure}[!htbp]
\centering
\includegraphics[width=.72\linewidth]{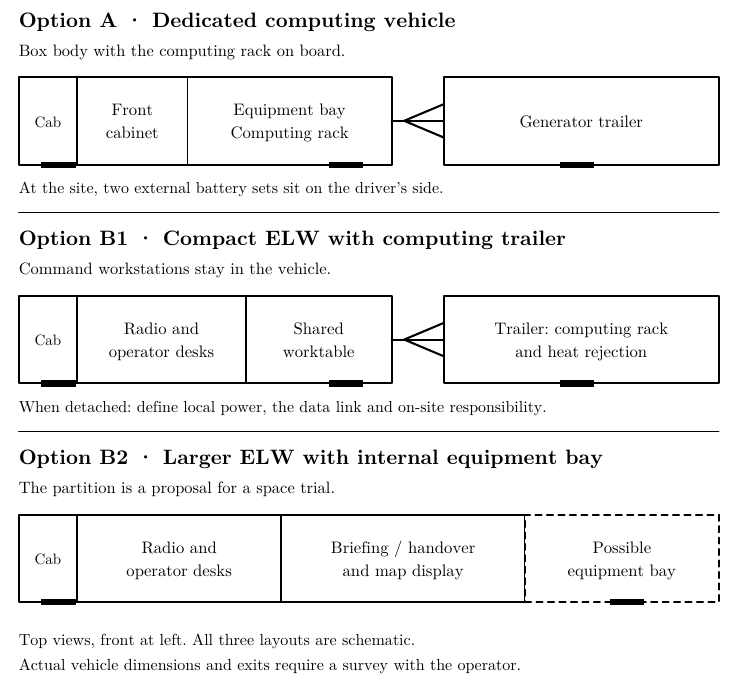}\par\smallskip
\includegraphics[width=.72\linewidth]{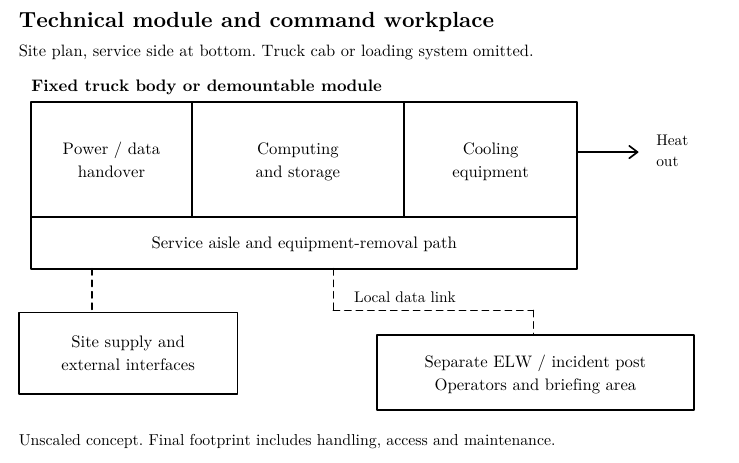}
\caption{The upper diagrams compare a dedicated vehicle towing a generator (A), a compact ELW towing the computer (B1) and a larger ELW with an equipment bay (B2). Below, a truck body or demountable module (C) houses the equipment separately from the command post.}
\label{fig:concept-b}\label{fig:concept-c}
\end{figure}

Available space depends on how the team works. For example, in the Berlin Fire Brigade's compact command vehicle (\emph{Einsatzleitwagen}, ELW~1), three people can share a table, including one radio operator. Its ELW~2 has twelve briefing seats and four separate radio workstations~\cite{BerlinELW}. Figure~\ref{fig:concept-b} compares ways to accommodate a computer alongside these duties.

\subsubsection{B1. Computing trailer}
Towing the rack and cooling equipment preserves the compact ELW's workstations. We assume that each ELW tows only one trailer, so it cannot also tow a generator. The site therefore needs a separate power supply. This configuration would require checks on towing and nose load limits, remaining payload after conversion and manoeuvring space. When the ELW moves, record who stays with the trailer, how long crews lose service and who verifies reconnection. If nobody can stay, include a controlled shutdown and restart.

\subsubsection{B2. Onboard computing}
A larger ELW could give up part of its briefing area for an equipment bay. Even with enough seats, two officers might lose their shared view of a map. Before and after conversion, a team can take radio calls and update the map during a handover. Check speech intelligibility with cooling active, maintenance access and continuity of radio and reporting during computer shutdown.

\subsubsection{C. Truck or demountable module}
A fixed equipment room ties up the truck for the entire deployment. A demountable module frees the carrier if the site allows unloading and a compatible vehicle can return. Hook-lift bodies and ISO containers need different handling equipment. Check manoeuvring space, the service aisle with doors open, power and data connections and outdoor heat rejection.

The experience of St~John Ambulance in New Zealand illustrates why a relocatable data centre can be useful. The 2011 Christchurch earthquake severely damaged its emergency operations building and data centre. With only a five-year lease at the replacement site, the service chose a containerised data centre that it could take with it on its next move~\cite{Rittal}.

\subsection{Temporary incident networks and external connectivity}\label{sec:backhaul}

At Summer Breeze 2024, Fraunhofer and partners linked Malteser medical posts to incident command by private 5G and wireless backhaul~\cite{FraunhoferRelay}. We also consider linking two independently powered mast trailers to the station via the Silent Engine. The Silent Engine would host the private mobile core and local authentication so crews could work through a public network outage.

\begin{figure}[!htbp]
\centering
\begin{minipage}[b]{.60\linewidth}
\centering\includegraphics[width=\linewidth]{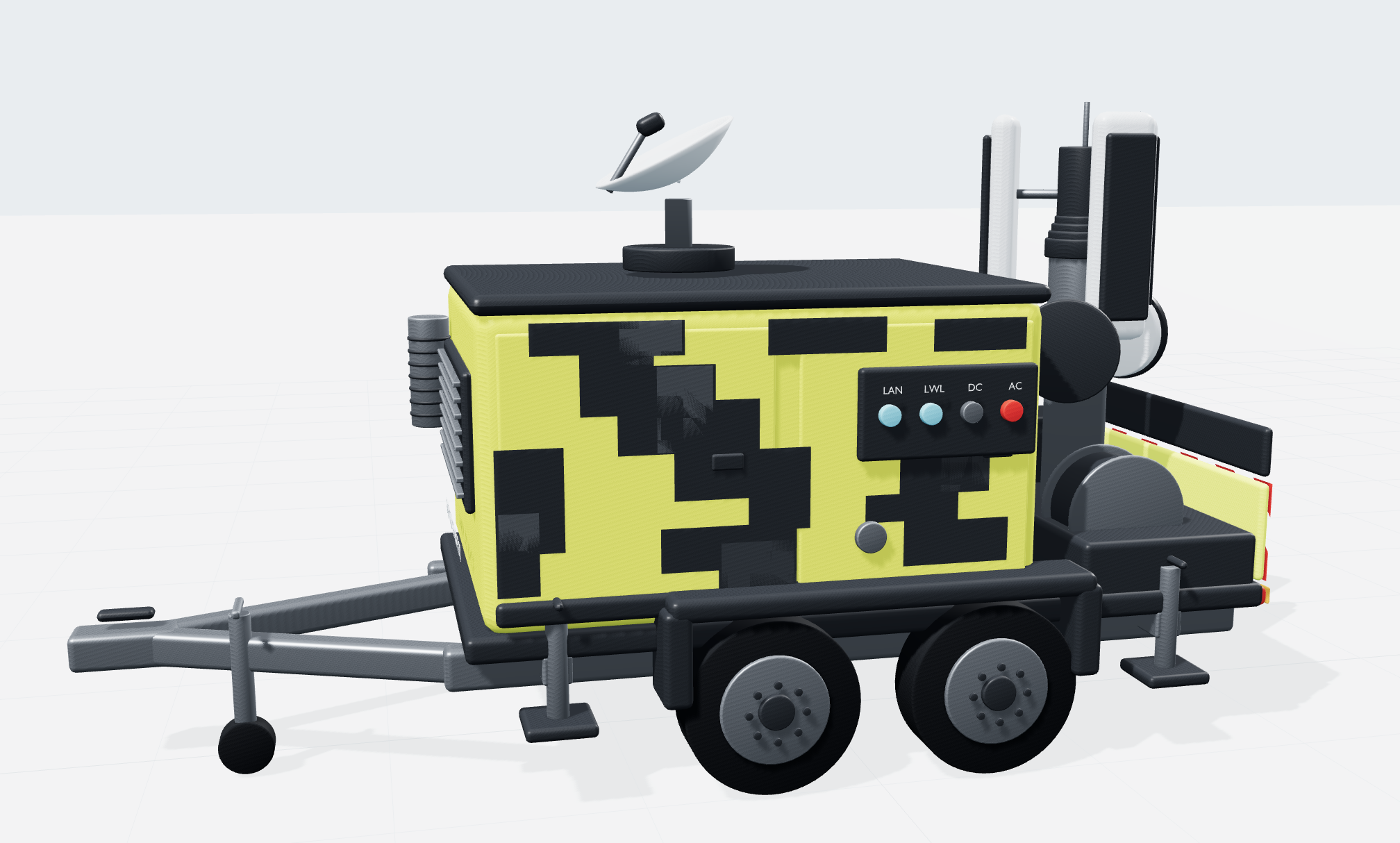}\\[-1pt]
{\small (a) Equipment and interface panel}
\end{minipage}\hfill
\begin{minipage}[b]{.37\linewidth}
\centering\includegraphics[width=\linewidth]{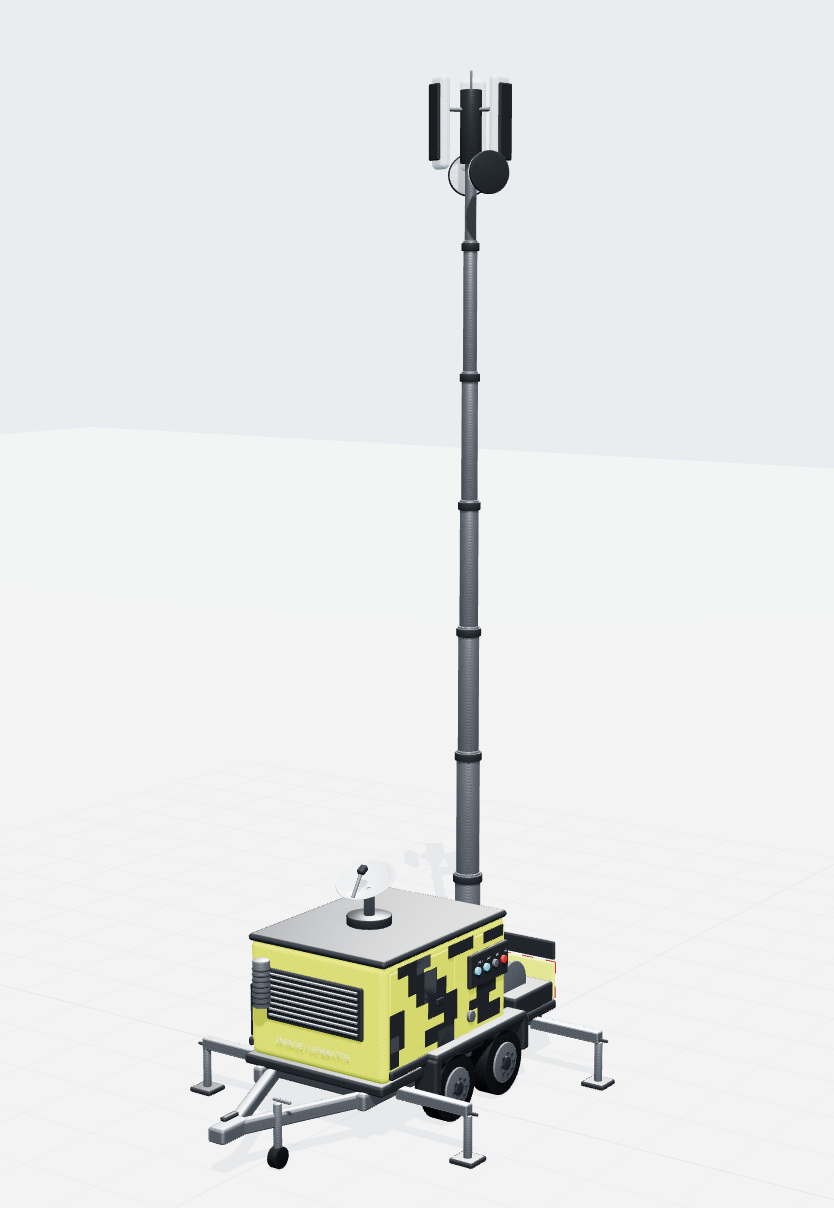}\\[-1pt]
{\small (b) Mast deployed}
\end{minipage}
\caption{Two views of one proposed relay trailer at different scales. The side view shows the satellite terminal and LAN, fibre and power connections. The deployed view shows the telescopic mast and stabilisers.}
\label{fig:relay-trailer}
\end{figure}

\subsubsection{Local access and mast placement}\label{sec:relay-trailers}

An enrolled vehicle router gives crew tablets private LTE or 5G access through a trailer. Directional links carry traffic to the hub directly or via another trailer. Cell handover requires overlapping coverage and support in the core. An ELW can connect by Ethernet or fibre. For a crew requesting a summary, only the request and reply cross the radio link. At the hub, vLLM could serve the model and a local Model Context Protocol (MCP) service could provide authorised access to incident records.

In the model, the trailer mast reaches 11.3~m (Fig.~\ref{fig:relay-trailer}) and the vehicle mast about 4.8~m. The proposed 5~km directional hop needs a clear radio path. A separate calculation for vehicle access at 3.75~GHz assumes antenna heights of 8 and 3~m in open or lightly built terrain. The vehicle uplink limits range to 1.97~km with a 10~dB fade margin or 5.14~km without one. The calculation omits terrain profiles and individual buildings, so the gain from a taller mast remains unknown.

Local geographic information system (GIS) tools could calculate terrain profiles and radio paths. Tencent Hy4 or Kimi K3.1 Pro could use these results to rank accessible sites by how many required endpoints they serve. Compare each model's shortlist with a radio planner's and test each predicted link from crew positions. This method awaits field validation.

Supplement S2 gives the link and energy assumptions. At a mean load of 1.2~kW each trailer needs 28.8~kWh daily. We assume a generator output of 2.0--2.7~kWh per litre and 85\% efficiency from generator to load. With a 25\% allowance, we calculate a fuel requirement of 15.7--21.2~L per day. At that rate, 200 usable litres would last 9.4--12.8 days. Measure charging losses and generator efficiency under actual communications loads.

\subsubsection{External links and public emergency calls}

The vehicle could use an LTE router with an external antenna and an authorised SIM, 5G where available, or satellite backhaul via Starlink Mini or Eutelsat OneWeb. Each satellite service needs a compatible terminal, subscription and clear sky view~\cite{ProjectArchive,OneWebCommand}. Compare roof and portable installations for setup time, power and throughput. Providers may share a tower or transmission route, and two terminals can share a power supply.

The private network requires spectrum authorisation for the intended area~\cite{GermanLocalSpectrum}. Public 112 calls from ordinary phones require operator integration. Count this service as available only after the operator and the responsible emergency call centre verify that the centre receives both the call and the caller's location~\cite{GermanEmergencyCalls}. Staffed posts can relay residents' reports by an agreed route.

Replay a corrected report over cellular and satellite links, then with both down. Interrupt each active link after local acceptance and before station acknowledgement. Record receipt delay, missing or duplicate reports and the age of the last confirmed revision. If a field terminal using the station server meets the deadline over identical links, the gain in reach is attributable to the network. The result would leave the need for mobile inference open.

\FloatBarrier\section{Compute hardware and model performance}\label{sec:hardware}

\subsection{How much work must the server complete?}\label{sec:energie0}

A status message and a situation report that draws on several documents place different demands on the server. Across 100 vehicle crews, we assume three arrival rates for text tasks, ranging from 0.667 through 1.444 to 3.667 tasks per second. Audio and still images have separate budgets~\cite{ProjectArchive}. At a target utilisation of 65\%, the middle profile requires a service capacity of \(1.444/0.65\approx2.22\) tasks per second, or about 133 per minute. The highest profile requires 5.64 tasks per second.

For each profile, we propose replaying the same operator requests and scheduled roster changes with and without concurrent software development. We would keep input and output lengths, concurrency, software versions and the power cap fixed. A transaction counts only when the destination service accepts it. A server may still answer questions while roster updates wait in a queue. We would record queue age by service, the 95th percentile of time to final receipt, timeouts, factual errors and energy per correct, timely completion. We would test both from a cold start and at thermal equilibrium.

\subsection{Server capacity and model memory}\label{sec:silicon}

For Concept~A, we propose the Supermicro AS-8126GS-NB3RT with HGX B300 (8U, 119~kg). Its six power supplies operate in a \(3+3\) configuration and are rated at up to 6.6~kW each, depending on input voltage~\cite{SupermicroAMD,ProjectArchive}. Average and peak demand remain unmeasured. We model two separate conditions, a sustained 15~kW IT peak for the heat balance and a 5~kW IT cap before battery transfer (Sections~\ref{sec:energie3} and~\ref{sec:energie4}).

\begin{table}[!htbp]\centering\small
\caption{Compute platforms for the same incident workload. GPU memory is nominal. Only the B200 reference has a specified maximum system input in this comparison.}\label{tab:accelerators}
\begin{tabularx}{\linewidth}{@{}L{.31\linewidth}L{.22\linewidth}Y@{}}
\toprule
\textbf{System} & \textbf{GPU memory} & \textbf{Question for the trial}\\
\midrule
Supermicro HGX B300~\cite{SupermicroAMD,NVIDIAHGX} & \(8\times288\)~GB, 2,304~GB total & Can the reference model and concurrent requests share the available memory at the vehicle's power limit?\\
\addlinespace
NVIDIA DGX B200~\cite{DGXB200} & 8 GPUs, 1,440~GB total & Is offloading necessary, and how does power draw compare with the 14.3~kW maximum?\\
\bottomrule
\end{tabularx}
\end{table}

For both platforms in Table~\ref{tab:accelerators}, the reference configuration uses GLM-5.3 with native BF16/F32 weights and a BF16 key--value (KV) cache. The checkpoint index lists 1.507 decimal TB of weights alone~\cite{GLMCheckpoint}. On a decimal basis this exceeds the 1.440~TB listed for the B200 system. NVIDIA lists 288~GB per B300, while the server specifications also give a figure of 270~GB~\cite{NVIDIAHGX,SupermicroAMD}. We use the nominal 288~GB for screening. Deployment requires checking allocatable bytes on each GPU. Partitioning, intermediate tensors and the cache for concurrent requests determine peak demand. First run the same checkpoint at the station and in each vehicle that can accommodate the server. Test host RAM offloading separately because transfers can increase latency.

For the DeepSeek V4 Flash preview on four B300 GPUs, SGLang reports two profiles. Time to first token was 0.360~s in the low-latency profile with up to 16 concurrent requests and 1.317~s in the balanced profile with up to 64. Each request contained 8,192 input and 1,024 output tokens~\cite{SGLangData,DeepSeekFlash}. This test used a different model and precision from the GLM configuration. Two such instances on the vehicle would share the host, fans and power limit. Their combined throughput requires a separate measurement.

Kimi K3.1 Pro scores 43 points on the Artificial Analysis Intelligence Index v5.1.1. At maximum reasoning effort, DeepSeek V4.1 Flash scored 31 points for release 1017 and 40 for release 1214~\cite{AAOpenNow}. Mistral 5 Nano scores three points below Mistral 5 Flash and needs about a quarter of the storage for weights (Table~\ref{tab:openweight-screen}).

Benchmark rankings alone tell us little about how well a model handles fire service and EMS tasks. On the separate Artificial Analysis \emph{Healthcare \& Medical Index}, NVIDIA Nemotron~3.5 Super~VL scored 20~points and GPT~OSS~120B at \emph{high} reasoning effort scored 6~\cite{AAHealthcarePair}. In a few exploratory trials, GPT~OSS~120B responded faster than Nemotron on some tasks and, in our judgement, reasoned more clearly. We observed this when generating duty rosters and especially when answering specialist questions in emergency medicine and firefighting. These observations motivate a controlled comparison. We did not perform a statistical analysis.

\begin{table}[!htbp]\centering\small
\caption{Selected open-weight models on the Artificial Analysis Intelligence Index v5.1.1 on 25 December 2026. GLM-5.3 and GPT~OSS~120B serve as memory references.}\label{tab:openweight-screen}
\setlength{\tabcolsep}{4pt}
\begin{tabularx}{\linewidth}{@{}Yrlrrr@{}}
\toprule
\textbf{Model} & \textbf{Index} & \textbf{Format} & \textbf{Files (GB)} & \textbf{B300s} & \textbf{RAM (TB)}\\
\midrule
Kimi K3.1 Pro & 43 & MXFP4 mixed & 1,561.3 & 6 & 1.64\\
DeepSeek V4.1 Flash 1214 & 40 & FP4/FP8 mixed & 510.3 & 2 & 0.58\\
Mistral 5 Flash Preview & 37 & MXFP4 mixed & 258.3 & 1 & 0.33\\
Amazon Ergo & 35 & MXFP4 mixed & 626.1 & 3 & 0.70\\
Mistral 5 Nano Preview & 34 & MXFP4 mixed & 63.29 & 1 & 0.14\\
Tencent Hy4 & 32 & BF16/F32 & 1,548.9 & 6 & 1.62\\
\midrule
GLM-5.3 & --- & BF16/F32 & 1,506.7 & 6 & 1.58\\
GPT~OSS~120B & --- & MXFP4 mixed & 65.25 & 1 & 0.14\\
\bottomrule
\end{tabularx}
\par\smallskip\raggedright\fontsize{8.5pt}{10.3pt}\selectfont
We sum the top-level Safetensors files including headers~\cite{WeightsKimiDec,Weights1214,WeightsMistral5,WeightsErgoDec,WeightsNano,WeightsHYDec,WeightsGLMDec,CityOSS120}. GPU counts round up at 288~GB per B300 for weights alone. Host RAM assumes one copy plus 64~GiB, rounded up to 0.01 decimal TB.
\end{table}

Each checkpoint individually falls below the nominal capacity of eight B300s. Even if a token activates only some experts, all must remain accessible. Loading can expand the tensors, while direct transfers to GPUs can reduce host memory demand. Measure both peaks at the intended context length.

Tencent's Hy4 is a multimodal language model that can process text and images together~\cite{WeightsHYDec}. The vLLM guide budgets about 1,859~GB of GPU memory for a checkpoint of 1,549~GB. For Kimi K3.1 Pro on eight B300s, the published configuration reduces the scheduler limit from 1,024 to 128 sequences because of KV cache capacity~\cite{RuntimeHy,KimiRuntimeDec}. How many concurrent requests meet their deadlines remains open.

\subsection{Timing the Mastermind Pulse}\label{sec:openweights}

The \emph{Pulse} is a timer signal that calls the Mastermind's language model so it can check for overdue reports even without new messages. Table~\ref{tab:kimi-pulse} compares sequential requests. The Mistral 5 Nano weight files alone are smaller than the nominal memory of one B300. The SGLang speed test split the model across four B300s and used shorter replies (256 tokens) than the GPT~OSS~120B test on one B300.

\begin{table}[!htbp]\centering\small
\caption{Time per reply and estimated replies per minute at one active request. Token counts give input/output lengths. The rates exclude retrieval, tool calls and confirmation by the receiving service.}\label{tab:kimi-pulse}
\setlength{\tabcolsep}{4pt}
\begin{tabularx}{\linewidth}{@{}Ylrrr@{}}
\toprule
\textbf{Model and engine} & \textbf{Hardware} & \textbf{Tokens} & \textbf{Time (s)} & \textbf{Replies/min}\\
\midrule
Kimi K3, vLLM & \(8\times\) B300 & 128/128 & 1.27 & 47.3\\
Kimi K3, vLLM with DSpark & \(8\times\) B300 & 128/128 & 0.69 & 87.5\\
Kimi K3.1 Pro, SGLang with DFlash2 & \(8\times\) B300 & 128/128 & 1.10 & 54.5\\
GPT~OSS~120B, vLLM & \(1\times\) RTX PRO 6000 & 128/128 & 0.75 & 79.7\\
\midrule
Kimi K3, vLLM with DSpark & \(8\times\) B300 & 8,000/1,000 & 5.30 & 11.3\\
GPT~OSS~120B, vLLM & \(1\times\) B300 & 1,024/1,024 & 2.95 & 20.3\\
Mistral 5 Nano Preview, SGLang & \(4\times\) B300 & 1,024/256 & 0.68 & 88.7\\
\bottomrule
\end{tabularx}
\par\smallskip\raggedright\fontsize{8.5pt}{10.3pt}\selectfont
For 128 output tokens, we estimate \(t=t_{\mathrm{first}}+127/r\) from time to first token and decode rate \(r\) in tokens/s~\cite{AetherixShort}. We use measured latency for the longer K3 run~\cite{KimiK3Long}. Output throughput gives \(1{,}024/347\)~s for GPT~OSS~120B~\cite{EverX120} and \(256/378.4\)~s for Nano with NextN off~\cite{NanoSGLang}. Rates use \(60/t\) before rounding.
\end{table}

At six Pulses per minute, each turn has ten seconds. In the longer K3 run, inference alone took 5.30 seconds on average. To set the interval, measure the 95th percentile of time from activation to recorded outcome under competing incident traffic at the intended power cap. Include document retrieval and tool calls. Count late completions and timer ticks combined into one pending review~\cite{ProjectArchive}.

\subsection{When is a larger model worth the cost?}\label{sec:model-performance}

If a smaller local model such as GPT~OSS~20B misses an exception in a retrieved rule, test GPT~OSS~120B on the same passages. In a demonstration of self-reflective chain-of-thought (SRCoT), GPT~OSS~120B expanded a report from two of eight required fields to all eight during revision. It still described an identifier as missing although the cited record contained it~\cite{BroszioSRCoT}. Reviewers should score both models blind on the same unseen cases, including those the smaller model solved. Keep the prompt, passage order, reasoning effort and token budget fixed. Record errors corrected and introduced, review time, latency and power demand. If a smaller system meets the same quality and timing requirements at lower power, reassess which vehicles can supply the power and remove the heat.

\FloatBarrier\section{Power, cooling and continuity}\label{sec:power}

Fuel reserves and cooling capacity limit how long Concept~A can operate at the scene. We also estimate how much battery power a controlled shutdown would require.

\subsection{Supply at the station and in the field}\label{sec:energie1}

For a balanced three-phase supply, the active power is \(P=\sqrt{3}\,U I\,\mathrm{PF}\), with line-to-line voltage \(U\), current per line \(I\) and power factor \(\mathrm{PF}\). At 400~V and an assumed power factor of 0.95, the ideal budgets for 16, 32 and 63~A are 10.5, 21.1 and 41.5~kW.

The DGX B200 alone at its maximum input of 14.3~kW would overload the 16~A supply. At 32~A it would leave 6.8~kW for cooling, networking, storage, charging and other loads~\cite{DGXB200}. Each station would need a full shift of measurements on mains and backup power, including startup, simultaneous charging and priority loads. A qualified electrical designer would assess the connection, protection and transfer between sources~\cite{BBKPower,ProjectArchive}.

For the trailer we use the Atlas Copco QAS~60 FD S5 as a reference (48~kW prime power at 50~Hz). The manufacturer reports diesel use of 7.1~L/h at 24~kW and 9.8~L/h at 36~kW~\cite{QAS60}. The loads in Table~\ref{tab:fuel} cover all connected equipment. The towing vehicle needs its own fuel.

\begin{table}[htbp]\centering\small
\caption{Two alternative 24-hour load profiles for the generator trailer. Each starts with a nominal 220~L tank. The balance includes any unusable fuel and operating reserve.}\label{tab:fuel}
\begin{tabularx}{\linewidth}{@{}Y rrrr@{}}
\toprule
\textbf{Hours at 24 / 36 kW} & \textbf{Energy} & \textbf{Mean load} & \textbf{Diesel used} & \textbf{Balance}\\
\midrule
16 / 8 & 672~kWh & 28~kW & 192~L & 28~L\\
6 / 18 & 792~kWh & 33~kW & 219~L & 1~L\\
\bottomrule
\end{tabularx}
\end{table}

The second profile leaves just one litre, so crews would need to arrange refuelling before the day ends. Section~\ref{sec:backhaul} gives a separate estimate for the mast trailers.

\subsection{Heat balance while parked under a sustained peak load}\label{sec:energie3}

For a steady-state stress test, we hold a hypothetical 15~kW IT peak constant. The average load over a shift is unknown. Nearly all the electrical input becomes heat. Each Dometic FJX7~3000 roof unit is rated at 3~kW of cooling. Allowing 3.5~kW for the separate outside-air unit gives \(2\times3.0+3.5=9.5\)~kW. Even at those ratings, cooling falls 5.5~kW short of the server load alone~\cite{FreshJet,ProjectArchive}.

\begin{figure}[H]\centering
\includegraphics[width=.625\linewidth]{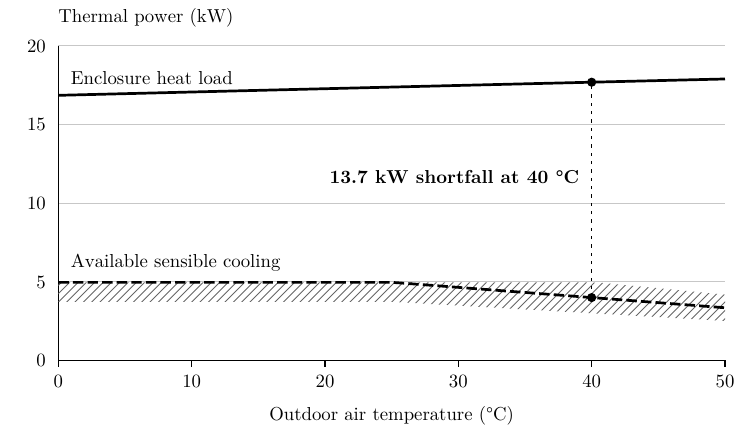}
\caption{Rooftop cooling cannot sustain a constant 15~kW IT load while parked. Hatching shows the effect of varying the cooling-capacity factor by \(\pm25\%\) with the airflow limit held constant~\cite{ProjectArchive}.}
\label{fig:thermal-sweep}
\end{figure}

For a vehicle parked in the sun at 40~\textdegree{}C, we assume 800~W/m\textsuperscript{2} of solar irradiance. We count only the roof units because power for the outside-air unit while parked is uncertain. Holding 25~\textdegree{}C inside requires removing 17.69~kW of heat from IT (15~kW), auxiliaries (2~kW), fans and the surroundings (0.69~kW). We apply a capacity factor of 0.80, a sensible heat ratio of 0.90 and a temperature factor of 0.925. The roof units then provide \(6\times0.80\times0.90\times0.925\approx4.00\)~kW of sensible cooling, leaving a modelled shortfall of 13.69~kW (Fig.~\ref{fig:thermal-sweep}).

This steady-state calculation cannot establish how long a brief peak is tolerable. That requires measuring the timing of peaks, the intervening load and server inlet temperatures over a shift.

\subsection{Battery reserve for saving records and shutting down}\label{sec:energie4}

Before the simulated outage (Table~\ref{tab:reserve}), we cap IT power at 5~kW. Networking and controls add 0.3~kW. The auxiliary battery in the front cabinet (12~V, 105~Ah) would have to supply 5.3~kW through an inverter for 30 seconds. Even without losses, this requires about 442~A at 12~V. Capacity alone cannot establish that the battery can deliver this current. At the assumed IT peak the demand would be 15.3~kW.

We assume separate battery sets for IT with auxiliaries and for cooling. Each combines a LINK MAX with three Instagrid ONE units (6.222~kWh in total, \(3\times3.6=10.8\)~kW, below the 15~kW peak)~\cite{LinkMax,InstagridOne,ProjectArchive}. Instagrid permits only one appliance per 400~V output and prohibits multi-socket outlets~\cite{LinkMax}. An electrical designer would need to verify a compliant solution for each group. The test must remain isolated from operations.

\begin{table}[!htbp]\centering\small
\caption{Estimated electrical loads during shutdown of Concept~A. Electrical compatibility still requires verification.}\label{tab:reserve}
\begin{tabularx}{\linewidth}{@{}YlL{.245\linewidth}rr@{}}
\toprule
\textbf{Phase} & \textbf{Duration} & \textbf{Power source for IT} & \textbf{IT and auxiliaries} & \textbf{Roof units}\\
\midrule
Detect outage & 30~s & Auxiliary battery & 5.3~kW & Off\\
Save and shut down & 8~min & External server set & 3.5~kW & Up to 3.358~kW\\
Cool down & 2~min & External server set & 0.5~kW & Up to 3.358~kW\\
\bottomrule
\end{tabularx}
\end{table}

The first 30 seconds require 0.044~kWh. The server then needs 3~kW for eight minutes, and networking, controls and the fan need 0.5~kW for ten minutes (0.483~kWh in total). At 230~V and unity power factor, the two roof units would draw up to \(2\times230\times7.3=3{,}358\)~W using the rated current limit~\cite{FreshJet}, or up to 0.560~kWh in ten minutes. Testing must account for the LINK MAX self-test at start-up (about 12 seconds)~\cite{LinkMax} and verify power, uninterrupted transfer and cooling.

\FloatBarrier\section{How to test the design}\label{sec:evaluation}

We propose starting the evaluation at the station. Its primary measure is the share of all issued tasks for which the intended recipient receives a correct, adequately sourced result on time. The denominator includes lost requests, timeouts and interrupted runs. The teams agree on deadlines, acceptable record loss and serious errors before seeing the cases. German civil protection exercises provide a precedent for testing organisations against fictional events~\cite{LUEKEX,BSI2004}.

\subsection{Autonomy and decision quality}\label{sec:automation-evaluation}

Give each team the same cached map, documents, staffing records and time-stamped reports. Include an inconsistent timestamp and a correction that arrives after the first draft. In the first condition, teams use forms, search and a rule-based scheduler. The second adds an AI draft with links to the underlying reports. The third adds background software development under the same workload and power cap as the second.

Rotate the order of the three conditions across teams and use equivalent, previously unseen cases. Two experienced assessors, unaware of the configuration where possible, should independently count unsupported claims, missed corrections, unfilled duties and decisions made outside the mandate. Record the time to check and correct the draft through final delivery. Asking for clarification can be the right response when the evidence is incomplete. Claiming that an unconfirmed crew has arrived is a failure even if the service responds immediately.

For \(N>0\) issued workflows, let \(E\) count those eligible for automation under the agreed policy and \(C\) count eligible workflows completed correctly, on time and without unplanned intervention. Report both
\[
 A_{\mathrm{eligible}}=C/E,\qquad A_{\mathrm{all}}=C/N .
\]
Suppose 18 of 20 issued workflows are eligible. Completing all 18 as specified gives 100\% among eligible workflows and 90\% overall. If a technician fixes one roster, these become \(17/18\) and \(17/20\). When no case is eligible, the first fraction is undefined. Publish exclusions, abstentions and reasons for intervention with the fractions. A correct final answer can conceal hours of manual repair.

\subsection{Recovery with the external link unavailable}\label{sec:dgm1}

On an isolated system, compare fixed-interval checkpoints, a deterministic rule based on pending work and remaining energy, and agent-requested checkpoints. Use identical records, software and energy limits. Interrupt each policy at the same undisclosed times during idle periods, active work and checkpoint writes. A separate recorder keeps the order of inputs and the acknowledgements the clients actually saw~\cite{NISTContingency}.

In a separate recovery variant, we interrupt power to the local computer just after the EMS crew confirms the handover (event E12 in the synthetic trace). We replay the confirmation after restart, before the external link returns. In the original trace the duplicate arrives after reconnection. The handover must count once. The fire request stays pending locally until the rejection arrives. A device with the old roster must show that it cannot verify the current assignment. Measure time to the first correct answer, lost acknowledgements, duplicate commitments and energy per checkpoint. In a separate deliberate-stop control, any unsolicited restart fails the test.

\newpage
\subsection{A deadline for moving the server}\label{sec:methodik0}

The link in the exercise fails at minute 8 and returns at minute 15. Crews need a useful local record during those seven minutes. For a separate, longer interruption, assume the command post needs a checked situation report within 60 minutes. The report must identify the latest correction, its source and any unresolved issues.

Measure elapsed time from the request until the recipient can use the result. For sequential deployment, the mobile time is
\[
 T_{\mathrm{mobile}} = t_{\mathrm{mobilisation}} + t_{\mathrm{travel}} +
 t_{\mathrm{setup}} + t_{\mathrm{verification}} .
\]
Assume 10 minutes to mobilise, 25 to travel, 15 to establish power and connectivity and 7 to verify the data, prepare the report and deliver it. The total is 57 minutes. Four extra minutes of travel would miss the deadline. If activities overlap, measure the actual elapsed time. A vehicle already at the scene warrants a separate comparison.

In this example, the mobile server makes a difference only if it delivers a correct, up-to-date report within 60 minutes and the station, its backup and the portable device all miss that target. We check how the vehicle received the latest correction and whether the same information could have reached a portable device. If copying the record suffices, the exercise has shown the value of transporting data. To demonstrate the value of computing on site, repeat with equal access to the correction and a task the portable device cannot finish in time.

\subsection{Reporting an injury during a network outage}\label{sec:injury-reporting}

The Bernau case motivates a second field comparison. A hospital may divert new arrivals while residents struggle to reach dispatch. Exercise both ordinary and elevated demand. Planning guidance discusses additional patients during extended outages, while observational results depend on concurrent hazards~\cite{BBKHospitalOutage,SheridanOutages}. The Bernau reports give no injury count~\cite{BernauUpdates,BernauRBB}.

Compare a staffed fire station, a neighbourhood reporting point and several posts connected by mast trailers. Repeat the distributed case with simple terminals and a log at each post, then with the Silent Engine. Keep the staff budget, incident locations and route to dispatch constant. Include residents' travel and waiting time. Count every incident, including unreachable cases, and time the receipt from dispatch. Record any hospital diversion separately and repeat after losing a relay. This comparison separates the benefit of additional reporting locations from that of the software running behind them.

\FloatBarrier\section{Limitations}\label{sec:limits}

The hypothetical incident we examined cannot establish reliability, crew acceptance or performance relative to human judgement. We have no field data on a fully autonomous implementation of the proposed system, including its DGM-inspired software development process. A vehicle may still depend on the station's power distribution or radio gateway. Concept~A cannot sustain a constant 15~kW IT load with the proposed cooling. Peak duration limits, payload margins and vehicle approval remain unverified. Supplement S1 estimates EUR~1.07 million for an earlier van design, including VAT and contingency. The revised layouts require separate estimates. The earlier design assumes 98,480~kWh per year including cooling. At an illustrative Saxony-Anhalt tariff of EUR~0.3555/kWh, grid energy would cost about EUR~2,188 per month if on-site solar generation covered 25\% of demand, or EUR~2,917 without solar. These figures exclude the cost of solar generation, fixed and demand charges and generator fuel~\cite{HettstedtElectricity2026,SangerhausenBusinessTariffs}.

\newpage
\section{Conclusion}\label{sec:conclusion}

The Emergency Silent Engine is designed to keep fire services, emergency medical services and civil protection agencies working together when they lose access to a station or data centre. Within agreed limits, it could carry out assignments through to confirmed handover and develop missing software functions. A separate service could release those functions only after independent testing. Whether both processes can run without unplanned intervention under operational load remains open. Recovery succeeds only when crews can use the approved software and the last confirmed records to complete outstanding tasks. A mobile data centre offers an advantage if, even after travel and setup, it is the only option that delivers a correct, up-to-date result on time. Trials at the station could show whether the software reduces crews' workload and which tasks a portable device can handle on its own. If the data centre fails, an independently powered backup could let crews access confirmed reports, assignments and other information without having to enter them again. The prospect of protecting lives by reducing dispatch delays justifies testing whether this redundancy helps crews reach people sooner.

\section*{Declarations}
\subsection*{Study design and data availability}
This design study draws on project records, published specifications and prior research. The ancillary files contain the 112-entry hazard catalogue, a synthetic event sequence, the plotted thermal data, a summary of earlier cost assumptions (S1) and the relay network assumptions (S2). The event sequence specifies expected outcomes. No identifiable patient or personnel data were used.
\subsection*{Author contributions}
Fabian Broszio conceived the project, designed the feasibility study and led the AI research, including practical work with large language models and their testing. Broszio and Maximillian Schillinger developed the vehicle concept together, drawing on Schillinger's experience in vehicle construction. Schillinger created the 3D models and assessed the technical feasibility of the proposed hardware. Together, the authors synthesised the vehicle design records and the material from the language model tests.
\subsection*{Funding and competing interests}
The authors undertook this study on their own initiative as independent researchers. No external party commissioned the work. The authors declare no competing interests.
\subsection*{Use of generative AI}
The authors used OpenAI GPT 6.2 Astra Ultra and GPT 6.3 Ultra to help locate and organise source material, draft passages, prepare figures from the project materials and check calculations. AI also assisted with condensation, translation, language editing and reference checks. The authors retain responsibility for the manuscript.


\clearpage
\selectlanguage{ngerman}
\setcounter{section}{0}
\setcounter{figure}{0}
\setcounter{table}{0}
\setcounter{equation}{0}
\renewcommand{\theHsection}{de.\arabic{section}}
\renewcommand{\theHsubsection}{\theHsection.\arabic{subsection}}
\renewcommand{\theHsubsubsection}{\theHsubsection.\arabic{subsubsection}}
\renewcommand{\theHtable}{de.\arabic{table}}
\renewcommand{\theHfigure}{de.\arabic{figure}}
\renewcommand{\theHequation}{de.\arabic{equation}}
\null
\vskip 2em
\begin{center}
{\LARGE \textbf{Emergency Silent Engines}\\[5pt]
  \Large Eine Designstudie zu vollautonomen Rechensystemen\\
  für Feuerwehr, Rettungsdienst\\
  und Bevölkerungsschutz\par}
\vskip 1.5em
{\large\lineskip .5em\begin{tabular}[t]{c}Fabian Broszio \quad und \quad Maximillian Schillinger\end{tabular}\par}
\vskip 1em
{\large \par}
\end{center}
\par\vskip 1.5em
\pdfbookmark[0]{Deutsch}{edition-de}
\vspace{-1.6em}
\begin{abstract}
\noindent
Verlieren Einsatzkräfte die Verbindung zum Rechenzentrum, kann es genügen, diese wiederherzustellen. Fällt das Rechenzentrum selbst aus, brauchen sie unter Umständen vor Ort eine Kopie der dort betriebenen Dienste und der zugehörigen Daten. Wir untersuchen beide Fälle für Feuerwehr, Rettungsdienst und Bevölkerungsschutz. Die von uns vorgeschlagene Emergency Silent Engine verbindet ein Multiagentensystem, das auf stationären Servern laufen kann, mit einem mobilen Rechenzentrum, das am Einsatzort den Betrieb übernehmen könnte. Ein zentraler Agent gleicht Meldungen ab und verteilt Aufgaben. Getrennte Dienste bestätigen die Zuteilung von Ressourcen und regeln die Freigabe von Softwareänderungen, die andere Agenten entwickeln. Anhand eines fiktiven Einsatzes zeigen wir, welche bestätigten Zuteilungen und offenen Anfragen nach einem Neustart erhalten bleiben müssen. Wir vergleichen ein Spezialfahrzeug, einen Einsatzleitwagen mit Rechner an Bord oder im Anhänger und ein Rechenmodul auf einem LKW oder in einem Container mit stationären und tragbaren Alternativen. In unserem Rechenbeispiel beanspruchen das Ausrücken, die Fahrt, der Aufbau und die Bereitstellung eines geprüften Berichts 57 der verfügbaren 60~Minuten. Um den Nutzen der Rechenleistung vor Ort zu bestimmen, fragen wir, ob bei gleicher Datengrundlage allein der mobile Server rechtzeitig einen korrekten, aktuellen Bericht liefern könnte. Diese Designstudie stützt sich auf Projektunterlagen, Simulationen und technische Berechnungen. Ein Fahrzeug wurde weder gebaut noch erprobt.
\par\smallskip\noindent\textbf{Schlagwörter.} Einsatzdienst, KI-Agenten, Bevölkerungsschutz, mobile Rechentechnik, Wiederanlauf
\end{abstract}
\begin{center}
\small
\href{mailto:fabian.broszio@fu-berlin.de}{fabian.broszio@fu-berlin.de}
\quad
\href{mailto:mschillinger@rettungsdienst-msh.de}{mschillinger@rettungsdienst-msh.de}
\end{center}

\setlength{\parskip}{4pt plus 1pt}
\renewcommand{\bibfont}{\fontsize{9.5pt}{11.15pt}\selectfont}\setlength{\bibsep}{2.4pt plus .3pt minus .3pt}
\section{Einleitung}\label{de-sec:intro}

In dieser Studie untersuchen wir die \emph{Emergency Silent Engine} (ESE), unser Konzept für Feuerwehr, Rettungsdienst und Bevölkerungsschutz. Die ESE verbindet KI-Software zur Koordination von Einsätzen mit einem mobilen Rechenzentrum. Im Alltag könnte die Software auf der Wache laufen. Verlieren Einsatzkräfte den Zugriff auf den Server der Wache, könnte ein Fahrzeug mit eigener Stromversorgung und lokalem Funknetz denselben Dienst am Einsatzort bereitstellen.

In einem fiktiven Beispiel meldet die Besatzung eines Rettungswagens der Leitstelle per Funk, dass sie an der Klinik eingetroffen ist. Die Leitstelle muss noch wissen, ob das Klinikpersonal die Versorgung des Patienten übernommen hat. Auf eine Rückfrage per Funk kann die Besatzung antworten, ohne tippen zu müssen. Die ESE könnte die Antwort in Text umwandeln. Ein gro\ss{}es Sprachmodell (LLM) könnte dann die so erfassten Funksprüche ebenso wie Textnachrichten dem jeweiligen Transportauftrag zuordnen. Erst nach ausdrücklicher Bestätigung würde die Übergabe als abgeschlossen gelten. Wer den Funkspruch verpasst hat, könnte den aktuellen Stand im Einsatzprotokoll nachlesen oder sich von der ESE vorlesen lassen.

\subsection{Forschungsfragen}

\begin{enumerate}
\item \textbf{Autonomie.} Kann das System ohne ungeplante Eingriffe einen Auftrag bis zur Übergabe ausführen und eine fehlende Softwarefunktion entwickeln, testen und freigeben?
\item \textbf{Wiederanlauf.} Kann es nach einer unbeabsichtigten Unterbrechung die freigegebene Software und den zuletzt bestätigten Datenstand wiederherstellen und damit eine Einsatzaufgabe abschlie\ss{}en?
\item \textbf{Mobilität.} Wann können Einsatzkräfte durch die Verlagerung des Dienstes an den Einsatzort eine Frist einhalten, die sie mit dem Server der Wache, einem separat mit Strom versorgten Ersatzserver und einem tragbaren Ersatzgerät jeweils verfehlen würden?
\end{enumerate}

Wir beziehen die Vollautomatisierung auf die jeweils übertragene Aufgabe. So gehört die Zusage einer freiwilligen Einsatzkraft für eine Schicht zum vorgesehenen Ablauf. Muss dagegen ein Techniker den Dienstplan nach einem Softwarefehler von Hand korrigieren, ist das ein ungeplanter Eingriff. Qualifizierte Kräfte übernehmen Transport und Aufbau der Geräte. Die verantwortliche Organisation legt den Handlungsrahmen fest und kann den Dienst stoppen.

\section{Grundlagen und Anforderungen aus der Praxis}\label{de-sec:related}

\subsection{Was Einsatzkräfte schon ohne mobilen Server leisten können}

Rechentechnik vor Ort kann die Abhängigkeit von entfernten Diensten verringern~\cite{de-NISTFog}. In einer siebenstündigen Stromausfallübung bei Paderborn erprobten 125 Freiwillige in drei nachgestellten Dörfern den Nachrichtenaustausch per Smartphone~\cite{de-Alvarez}. Im Projekt CRIMP entstand eine lokale Lagekarte aus Meldungen, die Smartphones und tragbare Informationsboxen austauschten, sobald sie in Reichweite kamen. Mit ODK Collect lassen sich Formulare offline ausfüllen und später übermitteln~\cite{de-CRIMP,de-ODK}. Diese bereits verfügbaren Funktionen dienen uns als Vergleichsma\ss{}stab für die ESE.

Auch die Kommunikation lässt sich unabhängig vom Server wiederherstellen. Beim Hochwasser 2021 im Kreis Ahrweiler ermöglichten Satellitenterminals den Internetzugang, wo terrestrische Verbindungen ausgefallen waren~\cite{de-RLPFloodComms}. Als am 9.~Dezember 2026 in Bernau bei Berlin Strom und Wasser ausfielen, verwies die Stadt Menschen, die keinen Notruf absetzen konnten, an zwei Feuerwachen. Das Krankenhaus versorgte seine Patienten mit den vorhandenen Reserven weiter, leitete neue Notfälle aber zeitweise an andere Kliniken um~\cite{de-BernauUpdates,de-BernauRBB}. Im Beispiel mit dem Rettungswagen kann die Leitstelle den Eingang der Meldung bestätigen, bevor die Klinik die Übergabe bestätigt. Wir erfassen diese beiden Ereignisse daher getrennt.

\subsection{Auswahl der Anwendungen}\label{de-sec:evidence0}

Aus 123 Gefährdungen im Projektarchiv wählten wir 112 aus, bei denen Auswirkungen in Deutschland plausibel sind und mindestens ein Dienst die vorgeschlagene Anwendung nutzen könnte~\cite{de-ProjectArchive}. Tabelle~\ref{de-tab:hazards} zeigt sechs Beispiele. In einer Übung nach festem Drehbuch untersuchen wir im LLM-Simulator, wie sich Rettungswagen nach einer Zugentgleisung mit einem Massenanfall von Verletzten (MANV) koordinieren lassen. Ein zentraler KI-Agent, den wir als Mastermind bezeichnen, fasst für die Einsatzleitung die Einschätzungen dreier Fachagenten zusammen. Sie vertreten den Organisatorischen Leiter Rettungsdienst (OrgL), den Leitenden Notarzt (LNA) und die Einsatzleitung der Feuerwehr.

\begin{table}[htbp]\centering\small
\caption{Einsatzfragen und vorgeschlagene Softwarefunktionen. Die Auswahl ist keine Risikorangliste.}\label{de-tab:hazards}
\renewcommand{\arraystretch}{1.13}
\begin{tabularx}{\linewidth}{@{}L{.246\linewidth}Y@{}}
\toprule
\textbf{Gefährdung} & \textbf{Einsatzfrage und Softwarefunktion}\\
\midrule
Verkehrsunfall mit mehreren Verletzten & Welche Patientenübergaben hat die Klinik bestätigt? Das Register ordnet jeder Patientenkennung einen Transport und ein Aufnahmeteam zu.\\
\addlinespace
Zugentgleisung (MANV) & Wie viele Rettungswagen fehlen? Der Mastermind gleicht für den OrgL den Bedarf mit den freien Fahrzeugen ab.\\
\addlinespace
Stromausfall & Reicht der Kraftstoff für den Weiterbetrieb des Aggregats? Die Software kennzeichnet veraltete Messwerte und fordert eine neue Messung an.\\
\addlinespace
Personalausfall & Wer kann die Schicht übernehmen? Die Software gleicht den Dienstplan mit Qualifikationsnachweisen, Ruhezeiten und Verfügbarkeit ab.\\
\addlinespace
Waldbrand & Welcher Abschnitt braucht noch Löschwasser? Die Software ordnet den Anforderungen die Fahrten der Tanklöschfahrzeuge zu.\\
\addlinespace
Starkregen & Ist die angeforderte Pumpe verfügbar? Die Geräteübersicht verknüpft Standort, Auftrag und Freigabe.\\
\bottomrule
\end{tabularx}

\end{table}

Beim simulierten Zugunglück ist von vier angeforderten Rettungswagen nur einer frei. Der Übungsplan weist ihn dem Bereitstellungsraum zu. Würde die Software die Anforderung damit als erledigt markieren, könnte der OrgL übersehen, dass noch drei Fahrzeuge fehlen. Die Einsatzleitung muss auch erkennen können, wann sie nachfragen sollte. Nach einem Verkehrsunfall bleibt jede Patientenübergabe offen, bis die Klinik sie bestätigt. Beim Waldbrand bleibt die Anforderung von Löschwasser offen, bis die Abschnittsleitung die Lieferung bestätigt. Aktuelle Angaben zur Verfügbarkeit helfen, Doppelbelegungen zu vermeiden. Sagt eine Ersatzkraft für eine Schicht zu, bleibt eine konkurrierende Anfrage offen. Eine Pumpe steht erst nach ihrer Freigabe wieder zur Verfügung. Bei Stromausfall kennzeichnet die Software veraltete Füllstandsmessungen, damit die Logistik vor der Nachschubplanung den Tank prüfen kann. Im Simulator prüfen wir, ob die Software nach einer verspäteten Antwort nur die betroffene Teilaufgabe wieder aufnimmt. Beim Zugunglück sind Fahrzeugstatus und Modellantwort vorgegeben. Die Leistung an Bord und die Freigabe von Softwareänderungen im Einsatz wurden bisher nicht erprobt.

\section{Softwarearchitektur und Agentenframework}\label{de-sec:arch}

\begin{figure}[H]
\centering
\includegraphics[width=.75\linewidth]{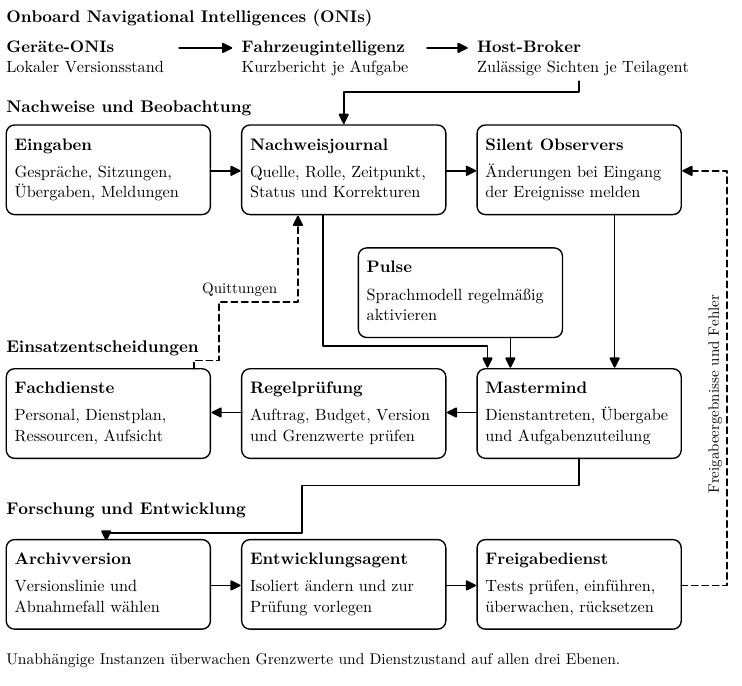}
\caption{Der Mastermind koordiniert die Arbeit auf dem lokalen Rechner.}\label{de-fig:mastermind}
\par\medskip
\includegraphics[width=.91\linewidth]{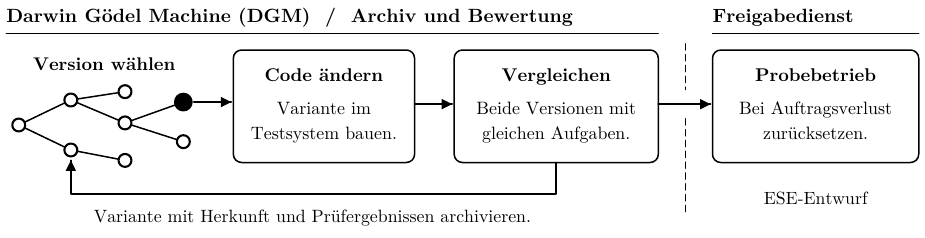}
\caption{Wie bei der DGM dient ein archivierter Agent als Ausgangspunkt für neue Varianten. Über den Probebetrieb entscheidet der Freigabedienst. Zurückgezogene Varianten bleiben im Archiv.}\label{de-fig:dgm-cycle}
\end{figure}

Wie wird aus der Meldung, dass ein Rettungswagen frei ist, ein verbindlicher Auftrag? Die Software erfasst die Meldung in einem gemeinsamen Protokoll, dem Nachweisjournal. Der Mastermind schlägt vor, den Wagen zum Bereitstellungsraum zu schicken. Um eine Doppelbelegung zu vermeiden, prüft der zuständige Fachdienst vor der Zuteilung, ob der Wagen noch frei ist (Abb.~\ref{de-fig:mastermind}).

Vorbild für die Weiterentwicklung der Software ist die Darwin Gödel Machine (DGM). Dieses KI-System verändert seinen eigenen Code und prüft anhand von Programmieraufgaben, ob die neue Version besser abschneidet~\cite{de-DGMConference}. Für diese Tests sehen wir eine vom Einsatzbetrieb getrennte Umgebung vor (Abb.~\ref{de-fig:dgm-cycle}).

\subsection{Wie der Mastermind Meldungen erhält und prüft}\label{de-sec:arch1}

Der Mastermind zerlegt ein Ziel in Teilaufgaben, verteilt sie auf die Fachagenten und verfolgt die Bearbeitung, bis eine Quittung eintrifft, ein Ausnahmefall auftritt oder die Frist abläuft. Adapter übernehmen Leitstellenmeldungen, Gerätemesswerte und Angaben zur Besetzung in das Nachweisjournal. Zu jeder Beobachtung gehören Quelle, Ort oder Betriebsmittel, Beobachtungs- und Eingangszeit, Gültigkeit und Status. Das Journal verknüpft Korrekturen mit früheren Einträgen und bietet getrennte Ansichten für Einsätze, Ressourcen, Personal und Software~\cite{de-ProjectArchive}.

Geräteagenten, die sogenannten Onboard Navigational Intelligences (ONIs), liefern Beobachtungen mit Versionsangabe. Der Fahrzeugdienst führt das vollständige Protokoll. Ein Host-Broker stellt jedem Fachagenten nur die für seine Aufgabe freigegebenen Felder bereit. Fehlt etwa eine Angabe zur Verfügbarkeit eines Rettungswagens, kann der Fachagent sie bei einer registrierten Quelle anfordern. Bei einer aktuellen Antwort prüft er nur den betroffenen Bericht erneut. Bei einer veralteten Antwort bleibt die Frage offen. Der Simulator verwendet dafür synthetische Daten~\cite{de-ProjectArchive}.

Im Rahmen ihrer Befugnisse melden Beteiligte auch Beschlüsse, Zusagen und offene Einsatzfragen aus Besprechungen, Einzelgesprächen und Dienstübergaben. Sie können vereinbarte Punkte eintragen, Protokolle importieren oder die Zusammenfassung einer genehmigten Mitschrift prüfen. Das Journal hält fest, wer wann in welcher Funktion zu welcher Aufgabe berichtet und wer die Meldung bestätigen darf. Vermutet eine Führungskraft, dass eine Reservemannschaft verfügbar ist, bittet der Mastermind deren Leitung um Bestätigung. Korrekturen erreichen alle, die sich auf die Meldung stützen. Vertrauliche Begründungen bleiben bei der zuständigen Stelle.

Der Mastermind nutzt eine für autonome LLM-Agenten typische Schleife. Das Agentenframework ruft das Sprachmodell auf, führt zulässige Aktionen aus und übergibt die Ergebnisse beim nächsten Aufruf~\cite{de-AgentLoop}. Das Modell kann diesen Aufruf nicht selbst starten. Bei dringenden Änderungen lösen ihn die Silent Observers sofort aus. Sie erkennen auch Duplikate, fehlende Quittungen und abgelaufene Nachweise. Bleiben Meldungen aus, prüft das System getrennt, ob die Quelle funktioniert, wie die Lage vor Ort ist und wer anwesend ist.

Das wiederkehrende Signal eines externen Zeitgebers nennen wir \emph{Pulse}. Es löst auch ohne neue Meldungen einen Modellaufruf aus. So kann der Mastermind die für ihn freigegebenen Journaleinträge prüfen und überfällige Berichte anfordern. Treffen während einer Prüfung mehrere Signale ein, folgt nur eine weitere Prüfung.

\subsection{Von der Warnung zum Auftrag}\label{de-sec:arch0}

Eine Pegelwarnung kann den Mastermind zum Beispiel veranlassen, die letzte Meldung eines Pumpwerks zu prüfen. Ob eine bestimmte Stra\ss{}e überflutet ist, muss gesondert belegt werden. Für jedes vorgeschlagene Werkzeug erfasst der Mastermind die Gefährdungskennung, die Beobachtung vor Ort und die betroffene Ressource. Er hält fest, wer entscheidet, welche Eingaben vorliegen, welche Ausgabe zulässig ist und welche Frist und welcher Abnahmetest gelten. Wir schlagen vor, Einsatzmeldungen über unseren Katalog mit 112 Gefährdungen passenden Werkzeugen zuzuordnen. Ein Abgleich mit den Gefährdungsprofilen von UNDRR und ISC~\cite{de-HazardProfiles} könnte den Vergleich von Meldungen erleichtern, die unterschiedliche Begriffe verwenden. So lie\ss{}e sich bei unterschiedlichen Gefährdungen dasselbe Werkzeug zur Überwachung der Notstromversorgung und der Kraftstoffvorräte nutzen. Der Mastermind prüft zunächst freigegebene Werkzeuge und dann alternative Einstellungen. Nur wenn der Bedarf ungedeckt und das angestrebte Ergebnis prüfbar ist, erteilt er einen Entwicklungsauftrag~\cite{de-ProjectArchive}.

Jeder Fachagent muss nach den aktuellen Verfahrensanweisungen arbeiten und die Prüffälle seiner Fachleitung bestehen. Das gilt auch, wenn mehrere Fachagenten dasselbe Sprachmodell nutzen. Die Fachagenten für Feuerwehr und Rettungsdienst prüfen Fahrzeugbereitschaft, Qualifikationen und ausstehende Übergaben. Der medizinische Fachagent ruft Handlungsanweisungen ab und legt klinische Fragen dem zuständigen medizinischen Fachpersonal vor. Der Fachagent für Psychologie und Krisenintervention leitet Hilfegesuche vertraulich weiter. Weitere Fachagenten entwerfen Übungen, prüfen Besetzung und Kosten oder reproduzieren Softwarefehler. Der Mastermind gleicht die Berichte anhand derselben Dienstplanversion ab und legt widersprüchliche Empfehlungen der zuständigen Führungskraft vor.

Vor jeder Aktion mit Au\ss{}enwirkung prüft eine unabhängige Kontrollinstanz Zweck, Gegenstand, Befugnisse, Gültigkeitsfrist, Budget und erwartete Datensatzversion. Nur der zuständige Dienst darf eine Änderung verbindlich speichern. Seine Quittung nennt die Aktionskennung, die neue Version und das Ergebnis. Bleibt die Antwort aus, fragt die Kontrollinstanz vor einem erneuten Versuch den Status des Vorgangs anhand der Kennung ab.

\subsection{Personalaufnahme, Dienstplanung und Dienstantreten}\label{de-sec:arch2}

Der Personaldienst erfasst Berechtigung, Verfügbarkeit und Anwesenheit getrennt. Eine Einladung nennt Funktion und Zeitraum. Über eine barrierefreie lokale Oberfläche kann die Person zusagen, Angaben korrigieren oder absagen. Der Dienst prüft bei Beschäftigten den Personaldatensatz, bei Freiwilligen Identität und Qualifikation. Anschlie\ss{}end kann er ein befristetes Konto einrichten und die Einweisung bestätigen lassen. In den Dienstplan gelangen Funktion, zulässiger Zeitraum und notwendige Einschränkungen. Zieht jemand die Zusage zurück oder läuft ein Nachweis ab, beginnt die Neuplanung.

Die Planung berücksichtigt Besetzungsbedarf, Qualifikationen, Verfügbarkeit, Dienstüberschneidungen, Wegezeiten, Ruhezeiten und Übergaben. Unter den zulässigen Plänen haben jene mit den wenigsten Lücken Vorrang. Danach zählen möglichst wenige Umbesetzungen und eine gleichmä\ss{}ige Belastung. Eine delegierte Änderung kann nach Eingang aller erforderlichen Zusagen automatisch erfolgen. Fehlt eine zulässige Lösung, sieht die diensthabende Führungskraft die unbesetzte Funktion, den Zeitraum und die entgegenstehenden Bedingungen. Die deutsche Feuerwehr-Dienstvorschrift FwDV~100 veranschaulicht die Aufteilung von Führungsaufgaben. Führungsentscheidungen bleiben bei der Einsatzleitung. Nachrichteneingang, Auftragsannahme, Übergabe und Befehlsgebung sind getrennt dokumentiert~\cite{de-FwDV100,de-ProjectArchive}.

Die Feuerwehr Leverkusen beschreibt ein morgendliches Antreten mit Diensteinteilung und Fahrzeugübernahme~\cite{de-LeverkusenWatch}. Wir schlagen vor, dass der Mastermind zum Dienstantreten aufruft und es leitet. Er erfasst die Anwesenheit jeder Person, fragt die abgebende Wachabteilung nach laufenden Einsätzen und Einschränkungen bei der Ausrüstung und verliest Aufgaben, Zuständigkeiten und Fristen. Muss zum Beispiel eine Ersatzpumpe geprüft werden, bleibt die Übergabe offen, bis die für die Ausrüstung zuständige Person der neuen Schicht den Auftrag annimmt. Die Pumpe bleibt bis zur Bestätigung des Prüfergebnisses gesperrt.

\subsection{Zwei Anfragen für dieselbe Ersatzkraft}\label{de-sec:arch3}

In unserem fiktiven Einsatzprotokoll fällt während eines Hochwassers die Datenverbindung der Feuerwehr aus. Feuerwehr und Rettungsdienst brauchen zur selben Zeit eine Ablösung und möchten dieselbe freiwillige Einsatzkraft einteilen. Da die Feuerwehr den gemeinsamen Dienstplan nicht erreicht, speichert ihr Gerät die Anfrage vor Ort. Die Schicht bleibt als unbesetzt markiert, denn die Feuerwehr hat noch keine Zusage.

Der Rettungsdienst hat weiterhin Zugriff auf den Dienstplan. Die Ersatzkraft sagt dem Rettungsdienst zu. Die Software prüft, ob die Person für die Aufgabe qualifiziert ist und die Ruhezeit eingehalten hat. Dann trägt sie die Ersatzkraft in den Dienstplan ein. Die Besatzung bestätigt die Übergabe. Sobald die Feuerwehr wieder Zugriff hat, sieht sie, dass die Ersatzkraft bereits für den Rettungsdienst eingeteilt ist. Sie muss also jemand anderen finden.

Nach Wiederherstellung der Verbindung kann dieselbe Bestätigung zweimal ankommen. Die Software muss die zweite Nachricht als Kopie erkennen. Die Übergabe zählt nur einmal und bleibt abgeschlossen.

\section{Softwareentwicklung und Wiederanlauf}\label{de-sec:dgm}

Wie könnte das System selbst einen Fehler bei der Verarbeitung doppelter Bestätigungen beheben? Vorbild ist die Darwin Gödel Machine (DGM) von Zhang und Kollegen~\cite{de-DGMConference}. Sie wählt einen Programmieragenten aus einem Archiv aus. Der Agent wertet seine Testprotokolle aus und ändert seinen eigenen Code, etwa das Werkzeug zum Bearbeiten von Dateien. Die Gewichte des Sprachmodells bleiben dabei unverändert.

Die DGM prüft die neue Variante an Programmieraufgaben. Lässt sich der Code kompilieren und kann der Agent weiterhin Code bearbeiten, nimmt die DGM die Variante mit ihren Testergebnissen ins Archiv auf. Auch eine zunächst schwächere Variante kann eine nützliche Änderung enthalten, auf der ein späterer Versuch aufbaut. So entstehen mehrere Entwicklungslinien. Wir übernehmen dieses Prinzip und trennen die Erprobung von der Freigabe für den Einsatz (Abb.~\ref{de-fig:dgm-cycle}).

\subsection{Unabhängige Prüfung, Freigabe und Rückkehr zur Vorversion}

In einer gesonderten Übungsvariante bauen wir gezielt einen Fehler ein. Trifft die Bestätigung der Besatzung zweimal ein, erscheint die abgeschlossene Übergabe wieder als offen. Die Überwachung sichert den Ablauf ohne Personenkennungen. Der Mastermind wählt die Ausgangsversion, legt Ziel und Rechenbudget fest und beauftragt einen Entwicklungsagenten mit der Korrektur.

Eine unabhängige Stelle vergleicht die Korrektur, die Ausgangsversion und ein festes Regelwerk an bisher unbekannten Fällen. Sie variiert Anzahl und Reihenfolge der Bestätigungen und prüft gleichzeitige Änderungen. Für alle drei Ansätze gilt dasselbe Rechenbudget. Die Korrektur soll Duplikate erkennen, ohne tatsächlich offene Übergaben auszublenden.

Für den Probebetrieb nehmen wir an, dass die Korrektur alle Tests besteht. Der Freigabedienst prüft Signatur, Testergebnisse und Befugnisse. Er aktiviert die Korrektur im Testsystem und hält die Vorversion bereit. Im nächsten Übungsschritt verschwindet dennoch eine offene Übergabe. Die Überwachung schlägt Alarm. Der Freigabedienst stellt die Vorversion wieder her, prüft ihre Integrität und kontrolliert, ob die offene Übergabe wieder sichtbar ist. Er archiviert die zurückgezogene Variante.

\subsection{Wie die Arbeit nach einem Stromausfall weitergeht}

Was passiert, wenn kurz nach der Übergabe der Strom ausfällt? In einem veralteten Dienstplan könnte die Ersatzkraft noch als frei erscheinen, obwohl sie schon beim Rettungsdienst im Einsatz ist. Deshalb müssen die Einsatzkräfte nach dem Neustart sehen, was bereits erledigt ist und was noch zu tun bleibt.

Der Rechner sichert die Angaben zur Software und den Arbeitsstand getrennt. Eine Liste nennt die freigegebene Softwareversion, das zu verwendende KI-Modell und die dazugehörigen Einstellungen. Eine Sicherungskopie enthält die bestätigten Meldungen und die noch offenen Aufgaben. Beim Neustart prüft der Rechner die Software anhand der Liste und lädt dann den gesicherten Arbeitsstand. In unserem Beispiel muss die Übergabe beim Rettungsdienst als abgeschlossen erscheinen. Die Feuerwehrschicht muss weiterhin als unbesetzt ausgewiesen sein. Kann ein Gerät den jüngsten Versionsstand nicht überprüfen, muss es das Alter seiner lokalen Kopie anzeigen und widersprüchliche Anfragen offenlassen.

Wie oft sollte der Rechner eine Sicherungskopie anlegen? Wir schlagen vor, drei Verfahren mit denselben Grenzen für Speicherplatz und Energieverbrauch zu vergleichen (Abschnitt~\ref{de-sec:dgm1}). Auch bei hoher Auslastung oder einem Fehler in der Entwicklungsumgebung müssen die Einsatzkräfte das Einsatzprotokoll und die Anwesenheitsliste einsehen und das System stoppen können. Eine unabhängige Überwachung kann die Rechenleistung begrenzen, Tests anhalten, Daten sichern und den Rechner herunterfahren. Hat eine befugte Person das Abschalten angeordnet, muss der Dienst auch nach Rückkehr der Stromversorgung ausgeschaltet bleiben.

\subsection{Öffentliches Mandat und Nachprüfbarkeit}

Teilt man eine freiwillige Einsatzkraft einem Dienst zu, kann sie einem anderen fehlen. Betroffene müssen wissen, wer die Entscheidung verantwortet und wer eine fehlerhafte Regel ändern kann. Wir schlagen vor, dass ein demokratisch verantwortliches öffentliches Gremium das Modell und das Agentenframework auf Zeit auswählt. Es legt Ziele, Befugnisse und Prüfkriterien fest und kann das Mandat ändern oder widerrufen. Innerhalb des Mandats darf der Freigabedienst eine geprüfte Fehlerkorrektur automatisch einspielen. Der Zugriff auf eine weitere Personaldatenbank erfordert eine neue Genehmigung.

Ein unabhängiger Dienst protokolliert das geltende Mandat, Genehmigungen, Versionen, Werkzeugaufrufe, Prüfungen und Quittungen. Korrekturen fügt er als neue Einträge an. Dazu passen wir ein Verfahren zur Prüfung digitaler Zertifikate an~\cite{de-RFC9162}. Jeder Eintrag erhält einen digitalen Fingerabdruck, den sogenannten Hashwert. Der Dienst fasst je zwei Hashwerte zu einem neuen zusammen und wiederholt diesen Schritt, bis nur noch ein Wert übrig ist. Diese Baumstruktur hei\ss{}t \emph{Merkle-Baum}, der oberste Hashwert \emph{Wurzelhash}. Er steht für den gesamten Protokollstand. Ändert sich nachträglich eine erfasste Zusage, ergibt die erneute Berechnung einen anderen Wurzelhash.

Der Dienst signiert den Wurzelhash zusammen mit der Zahl der Einträge. Unabhängige Prüfstellen vergleichen die signierten Stände und prüfen, ob die bestätigte Übergabe enthalten ist und alle bisherigen Einträge unverändert erhalten blieben. Sie gleichen die Einträge mit den Meldungen der Fachdienste ab. Vertrauliche Daten bleiben bei den zuständigen Stellen.

\clearpage\section{Physische Systemarchitekturen und Bereitstellung}\label{de-sec:vehicles}

Wo der Server steht, kann darüber entscheiden, auf welche Daten Einsatzkräfte zugreifen können. Bricht die Verbindung zum Server auf der Wache ab, sehen sie nur noch den Dienstplan, den sie zuletzt auf ihren Geräten gespeichert haben. Ein Rechner am Einsatzort könnte mit den dort verfügbaren Daten weiterarbeiten. Dazu braucht er Strom, Kühlung und eine Verbindung zu den Geräten der Einsatzkräfte.

Wir vergleichen den Betrieb derselben Software mit denselben Daten auf der Wache, an einem räumlich getrennten Ersatzstandort und auf drei mobilen Plattformen. Beim Einsatzleitwagen betrachten wir zwei Varianten, eine mit dem Server an Bord und eine mit dem Server im Anhänger. Alle Einheiten verfügen über lokal gespeicherte Dokumente und können auf Funk zurückgreifen. Wir vergleichen den Platzbedarf und schlagen vor, die Zeit von der Ankunft bis zur ersten gültigen Bestätigung zu messen. Die ersten vier Fälle in Tabelle~\ref{de-tab:modes} übertragen das DDIL-Schema (\emph{denied, degraded, intermittent, limited}) auf den Einsatzdienst~\cite{de-DDIL}.

\begin{table}[H]\centering\small
\caption{Funktionen, die bei Störungen verfügbar bleiben müssen. Jede Einschränkung ist gesondert zu prüfen.}\label{de-tab:modes}
\renewcommand{\arraystretch}{1.09}
\begin{tabularx}{\linewidth}{@{}L{.22\linewidth}Y Y@{}}
\toprule
\textbf{Störung} & \textbf{Zu erhaltende Funktion} & \textbf{Grenze der Automatisierung}\\
\midrule
Wache unerreichbar & Karten, Meldungen und den letzten bestätigten Dienstplan lokal anzeigen. & Alter der Kopie angeben. Änderungen zurückstellen, wenn der zuständige Dienst offline ist.\\
\addlinespace
Verspätete Meldungen & Letzten gemeldeten Status des Rettungswagens mit Uhrzeit anzeigen. & Vor erneuter Zuteilung die Verfügbarkeit bestätigen lassen.\\
\addlinespace
Wiederholte Abbrüche & Übergabe lokal speichern und bei erneuter Verbindung übermitteln. & Bis zur Bestätigung offenlassen. Mehrfach eingegangene Meldungen nur einmal zählen.\\
\addlinespace
Begrenzte Bandbreite & Standort, Hilfebedarf und Empfangsbestätigungen zuerst senden. & Bild- und Videoauswertungen zurückstellen und fehlende Anhänge kennzeichnen.\\
\addlinespace
Server überlastet & Einsatzprotokoll, Anmeldung der Kräfte, Quittungen und Stoppfunktion verfügbar halten. & Softwareentwicklung aussetzen. Bei zu langsamer Inferenz feste Formulare nutzen.\\
\addlinespace
Wechsel der Stromquelle & Bestätigte Vorgänge und offene Anfragen getrennt sichern. & Last reduzieren und bei knapper Reserve geordnet herunterfahren.\\
\bottomrule
\end{tabularx}
\end{table}

\subsection{Die Emergency Silent Engine als mobiles Rechenzentrum (A)}\label{de-sec:varianten0}

Teilen sich mehrere Server auf einer Wache oder in einem Landkreis eine Stromversorgung, können sie bei einer Störung gleichzeitig ausfallen. Für diesen Fall schlagen wir die \emph{Emergency Silent Engine} als mobiles Ersatzrechenzentrum vor. In Konzept~A sollen Server und Kühlung auf der Wache über einen 400-V-Anschluss und im Einsatz über einen Stromerzeuger auf dem Anhänger versorgt werden. Wir untersuchen, ob Batterien den Server lange genug in Betrieb halten könnten, um die Daten zu sichern und ihn geordnet herunterzufahren (Abschnitt~\ref{de-sec:energie4}). Mit einer aktuellen Kopie der Einsatzdaten könnten die Kräfte über das lokale Funknetz den Dienstplan abrufen und Übergaben dokumentieren. Bei einer Verlegung der Führungsstelle könnte das Fahrzeug am bisherigen Standort bleiben, sofern die Verbindung zu den Einsatzkräften bestehen bleibt.

\begin{figure}[H]
\centering
\includegraphics[width=.68\linewidth]{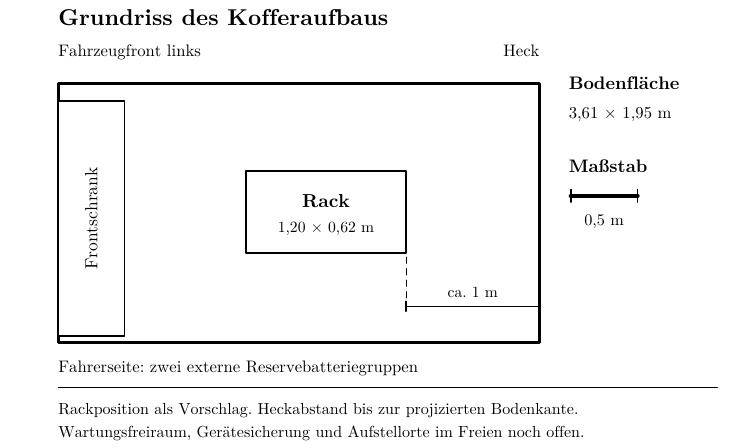}\par\smallskip
\includegraphics[width=.88\linewidth]{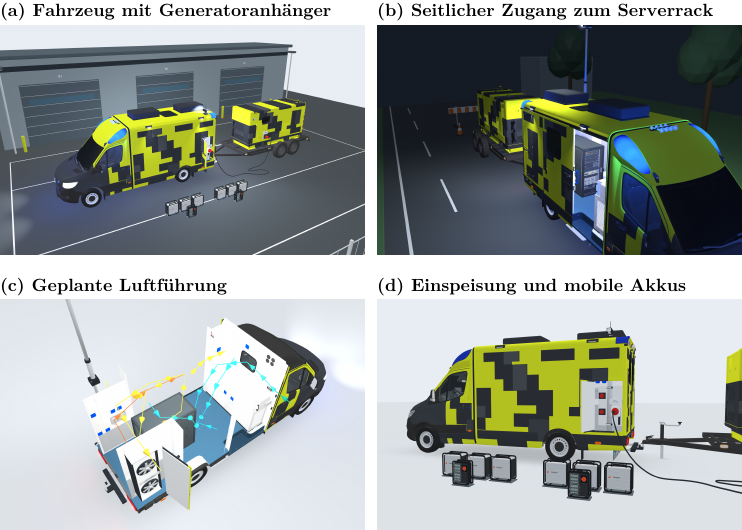}
\caption{Konzept A. Der Grundriss zeigt die vorgeschlagene Rackposition. Die vier Ansichten zeigen (a) den Anhänger mit Stromerzeuger, (b) den seitlichen Zugang zum Rack, (c) die geplante Luftführung und (d) zwei Batteriesätze am Stromanschluss. Abschnitt~\ref{de-sec:energie4} schätzt den Energiebedarf von IT und Kühlung getrennt ab.}
\label{de-fig:concept-a}\label{de-fig:model-views}
\end{figure}

In unserem 3D-Modell des Kofferaufbaus (Revision 04) ist die projizierte Bodenfläche etwa 1,95~m breit und 3,61~m lang. Vorn steht ein Schrank mit einer Grundfläche von etwa 1,76 mal 0,50~m. Das längs eingebaute Rack belegt 0,615 mal 1,202~m. Eine Verschiebung um 0,28~m nach vorn würde den Abstand zur hinteren Bodenkante von 0,72 auf rund 1~m vergrö\ss{}ern (Abb.~\ref{de-fig:concept-a})~\cite{de-ProjectArchive}.

Das Gehäuse des Supermicro AS-8126GS-NB3RT ist 0,950~m tief. Im Rack bleiben 0,252~m für Schienen, Steckverbindungen, Luftführung und Rahmen~\cite{de-SupermicroAMD}. Nach der Verschiebung wäre der Freiraum am Heck etwa 5~cm grö\ss{}er als die Gehäusetiefe. Ein Versuch in Originalgrö\ss{}e mit einem beschwerten Auszug kann zeigen, wo eine Fachkraft bei geöffneten Türen stehen, den Server herausziehen und ablegen kann. Vor dem Transport sind Gesamtmasse, Achslasten und Ladungssicherung zu prüfen. Au\ss{}en auf der Fahrerseite benötigen die beiden Batteriesätze je 0,8 mal 1,5~m. Zusätzlich ist Platz für den Stromerzeugeranhänger, die Deichsel, Kabelwege und den Zugang der Einsatzkräfte einzuplanen.

\FloatBarrier\subsection{Einsatzleitwagen und separate Technikmodule}\label{de-sec:varianten1}\label{de-sec:varianten3}

\begin{figure}[H]
\centering
\includegraphics[width=.72\linewidth]{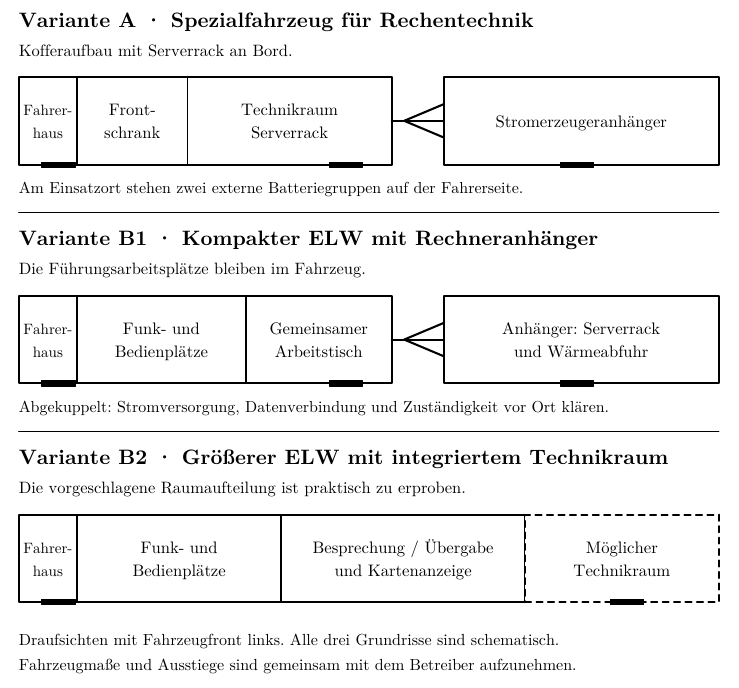}\par\smallskip
\includegraphics[width=.72\linewidth]{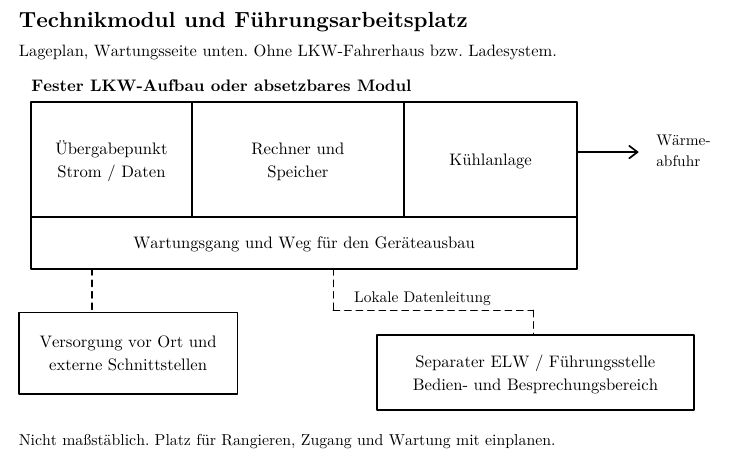}
\caption{Die oberen Skizzen vergleichen ein Spezialfahrzeug mit Stromerzeuger im Anhänger (A), einen kompakten ELW mit Rechner im Anhänger (B1) und einen grö\ss{}eren ELW mit Technikabteil (B2). Unten ist die Technik in einem festen LKW-Aufbau oder einem absetzbaren Modul (C) getrennt von der Führungsstelle untergebracht.}
\label{de-fig:concept-b}\label{de-fig:concept-c}
\end{figure}

Wie viel Platz für einen Server bleibt, hängt von den Aufgaben der Besatzung ab. Im kompakten Einsatzleitwagen (ELW~1) der Berliner Feuerwehr beispielsweise teilen sich bis zu drei Personen einen Tisch, eine davon am Funkarbeitsplatz. Der ELW~2 hat zwölf Besprechungsplätze und vier Arbeitsplätze in einem eigenen Funkraum~\cite{de-BerlinELW}. Abbildung~\ref{de-fig:concept-b} zeigt, wie sich neben diesen Arbeitsplätzen Rechentechnik unterbringen lie\ss{}e.

\subsubsection{B1. Rechner im Anhänger}
Fahren Rack und Kühlung im Anhänger mit, bleiben die Arbeitsplätze im kompakten ELW erhalten. Wir nehmen an, dass jeder ELW nur einen Anhänger ziehen kann. Ein zusätzlicher Stromerzeugeranhänger scheidet damit aus. Am Standort ist daher eine eigene Stromversorgung nötig. Zu prüfen wären hier die zulässige Anhänge- und Stützlast, die verbleibende Nutzlast nach dem Umbau und der Platz zum Rangieren. Bei einer Verlegung des ELW ist festzuhalten, wer beim Anhänger bleibt, wie lange der Dienst ausfällt und wer die erneute Verbindung bestätigt. Kann niemand bleiben, gehören kontrolliertes Abschalten und Neustart zur Übung.

\subsubsection{B2. Rechner an Bord}
In einem grö\ss{}eren ELW könnte ein Technikabteil einen Teil des Besprechungsraums belegen. Selbst bei genügend Sitzplätzen könnten zwei Führungskräfte den gemeinsamen Blick auf die Lagekarte verlieren. Vor und nach dem Umbau kann ein Team während der Dienstübergabe Funksprüche bearbeiten und die Karte aktualisieren. Zu prüfen sind die Sprachverständlichkeit bei laufender Kühlung und der Zugang zu den Geräten für Wartungsarbeiten. Au\ss{}erdem ist zu klären, ob Funk und Meldewesen beim Herunterfahren des Rechners ohne Unterbrechung funktionieren.

\subsubsection{C. LKW oder absetzbares Modul}
Ein fester Technikaufbau bindet den LKW für die Einsatzdauer. Ein absetzbares Modul gibt das Trägerfahrzeug frei, sofern vor Ort Platz zum Abladen ist und ein geeignetes Fahrzeug zur Abholung zurückkehren kann. Abrollbehälter und ISO-Container brauchen unterschiedliche Aufnahmevorrichtungen. Zu prüfen sind die Rangierfläche, die Breite des Wartungsgangs bei geöffneten Türen, die Strom- und Datenanschlüsse sowie die Wärmeabfuhr ins Freie.

Ein Beispiel für den Nutzen eines verlegbaren Rechenzentrums liefert der neuseeländische Rettungsdienst St~John Ambulance. Das Erdbeben von Christchurch 2011 beschädigte seine Leitstelle und das zugehörige Rechenzentrum schwer. Da der Mietvertrag am Ersatzstandort nur fünf Jahre lief, wählte der Rettungsdienst eine Containerlösung, die er beim nächsten Umzug mitnehmen konnte~\cite{de-Rittal}.

\subsection{Temporäre Einsatznetze und externe Anbindung}\label{de-sec:backhaul}

Beim Festival Summer Breeze 2024 verbanden Fraunhofer und seine Partner Sanitätsstellen der Malteser über ein privates 5G-Netz und eine drahtlose Rückanbindung mit der Einsatzleitung~\cite{de-FraunhoferRelay}. Wir erwägen au\ss{}erdem, zwei Mastanhänger mit jeweils eigener Stromversorgung über die Silent Engine mit der Wache zu verbinden. Die Silent Engine könnte das private Mobilfunkkernnetz und die lokale Authentifizierung bereitstellen, damit die Einsatzkräfte bei Ausfall des öffentlichen Netzes weiterarbeiten können.

\begin{figure}[!htbp]
\centering
\begin{minipage}[b]{.60\linewidth}
\centering\includegraphics[width=\linewidth]{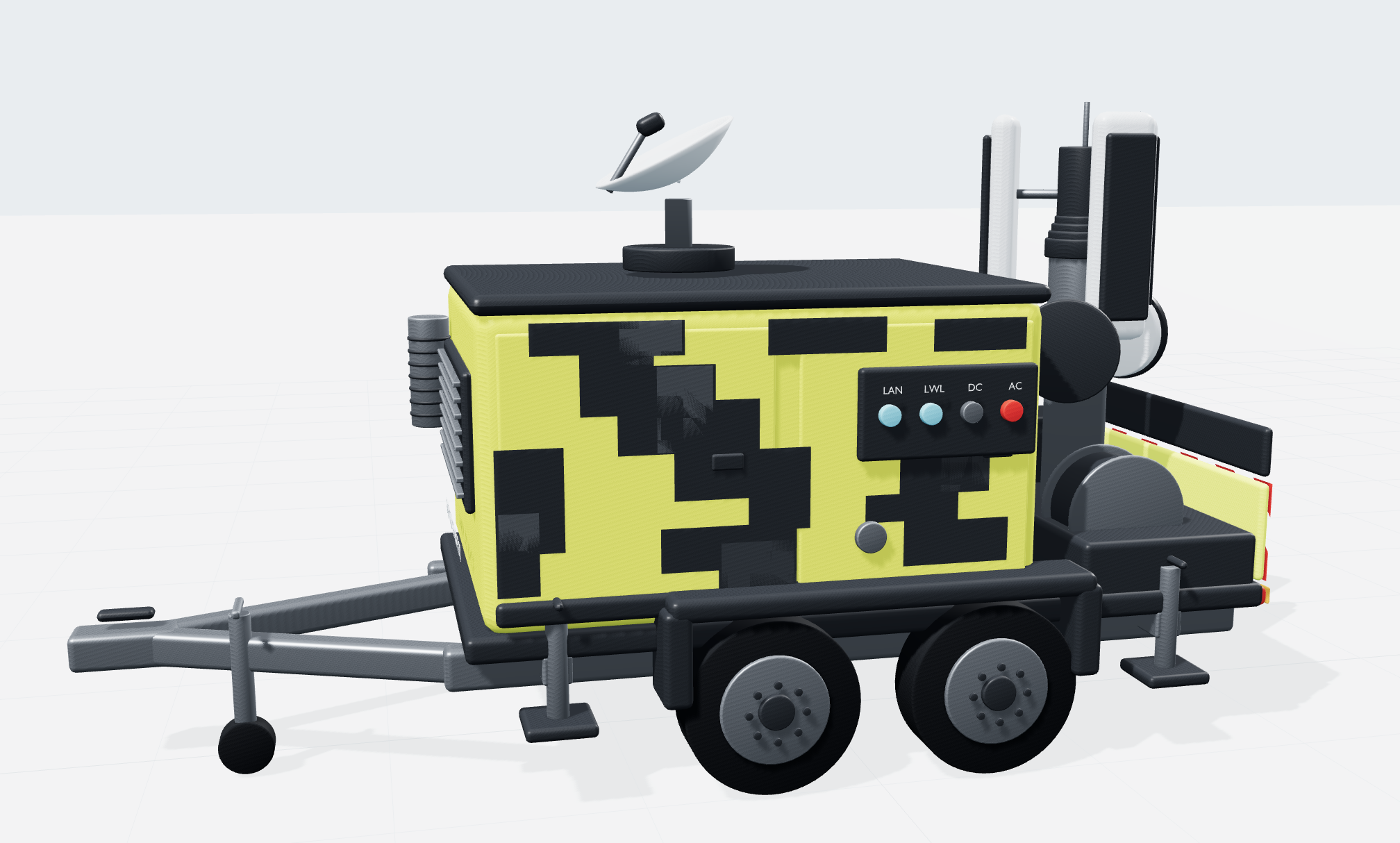}\\[-1pt]
{\small (a) Ausrüstung und Anschlussfeld}
\end{minipage}\hfill
\begin{minipage}[b]{.37\linewidth}
\centering\includegraphics[width=\linewidth]{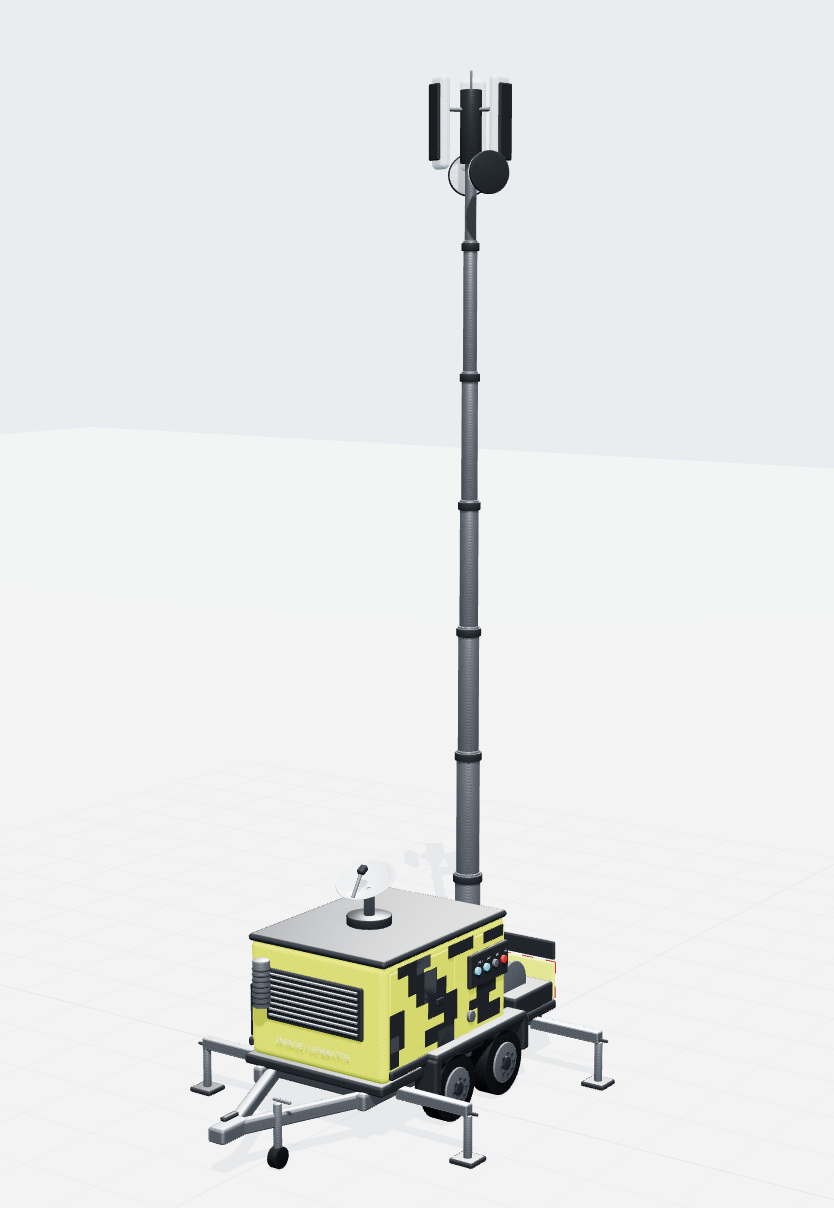}\\[-1pt]
{\small (b) Mast ausgefahren}
\end{minipage}
\caption{Zwei Ansichten des vorgeschlagenen Funkrelaisanhängers in unterschiedlichen Ma\ss{}stäben. Die Seitenansicht zeigt das Satellitenterminal und Anschlüsse für LAN, Glasfaser und Strom. Im Betriebszustand sind der Teleskopmast und die Stützen zu sehen.}
\label{de-fig:relay-trailer}
\end{figure}

\subsubsection{Lokaler Zugang und Maststandorte}\label{de-sec:relay-trailers}

Über einen registrierten Fahrzeugrouter und einen Mastanhänger erhalten die Tablets der Besatzung Zugang zum privaten LTE- oder 5G-Netz. Richtfunkstrecken führen direkt oder über einen zweiten Anhänger zur Silent Engine. Ein Zellwechsel erfordert überlappende Funkabdeckung und Unterstützung im Kernnetz. Ein ELW lässt sich über Ethernet oder Glasfaser anschlie\ss{}en. Fordert eine Besatzung eine Zusammenfassung an, laufen nur Anfrage und Antwort über Funk. Auf der Silent Engine könnte vLLM das Modell bereitstellen und ein lokaler Dienst über das Model Context Protocol (MCP) den berechtigten Zugriff auf Einsatzdaten ermöglichen.

Im Modell erreicht der Anhängermast 11,3~m (Abb.~\ref{de-fig:relay-trailer}), der Fahrzeugmast etwa 4,8~m. Die geplante Richtfunkstrecke von 5~km setzt einen freien Funkweg voraus. Eine gesonderte Rechnung für den Fahrzeugzugang bei 3,75~GHz nimmt Antennenhöhen von 8 und 3~m sowie offenes oder locker bebautes Gelände an. Die Übertragung vom Fahrzeug zum Netz begrenzt die Reichweite auf 1,97~km mit 10~dB Schwundreserve oder 5,14~km ohne Reserve. Da die Rechnung Geländeprofile und einzelne Gebäude ausspart, bleibt der Gewinn durch einen höheren Mast offen.

Ein lokales Geoinformationssystem (GIS) könnte Geländeprofile und Funkstrecken berechnen. Mit diesen Ergebnissen könnten Tencent Hy4 oder Kimi K3.1 Pro die zugänglichen Standorte danach ordnen, wie viele der benötigten Endgeräte sie versorgen. Für jedes Modell wäre die Vorauswahl mit der einer Fachkraft für Funknetzplanung zu vergleichen. Jede vorhergesagte Verbindung müsste an den Standorten der Einsatzkräfte überprüft werden. Diese Erprobung im Feld steht noch aus.

Anlage S2 enthält die Annahmen zu Funkstrecken und Energiebedarf. Bei durchschnittlich 1,2~kW benötigt jeder Anhänger täglich 28,8~kWh. Wir nehmen an, dass der Stromerzeuger je Liter Kraftstoff 2,0--2,7~kWh elektrische Energie liefert und davon 85\,\% bei den Verbrauchern ankommen. Mit einem Zuschlag von 25\,\% berechnen wir einen Kraftstoffbedarf von 15,7--21,2~L pro Tag. Bei 200 nutzbaren Litern reicht der Vorrat rechnerisch für 9,4--12,8 Tage. Ladeverluste und Wirkungsgrad des Stromerzeugers sind unter realer Kommunikationslast zu messen.

\subsubsection{Externe Verbindungen und öffentlicher Notruf}

Für die externe Anbindung kommen ein LTE-Router mit Au\ss{}enantenne und freigeschalteter SIM-Karte, gegebenenfalls 5G sowie Starlink Mini oder Eutelsat OneWeb infrage. Jeder Satellitendienst erfordert ein passendes Terminal, einen Vertrag und freie Sicht zum Himmel~\cite{de-ProjectArchive,de-OneWebCommand}. Dachmontage und tragbares Terminal sind nach Aufbauzeit, Leistungsaufnahme und Durchsatz zu vergleichen. Mehrere Anbieter können denselben Mast oder Übertragungsweg nutzen. Auch zwei Terminals können von derselben Stromversorgung abhängen.

Das private Netz erfordert eine Frequenzzuteilung für das Einsatzgebiet~\cite{de-GermanLocalSpectrum}. Damit die Bevölkerung über handelsübliche Mobiltelefone die 112 erreichen kann, muss ein Mobilfunkbetreiber das Netz einbinden. Der Dienst gilt erst als verfügbar, wenn Betreiber und zuständige Notrufabfragestelle geprüft haben, dass dort sowohl der Notruf als auch der Standort der anrufenden Person eingehen~\cite{de-GermanEmergencyCalls}. Besetzte Anlaufstellen können Meldungen der Bevölkerung auf vereinbartem Weg weitergeben.

Im vorgeschlagenen Versuch spielen wir eine korrigierte Lagemeldung zunächst über Mobilfunk und über Satellit ein, anschlie\ss{}end bei Ausfall beider Verbindungen. Wir unterbrechen jede aktive Verbindung, nachdem die Meldung vor Ort angenommen wurde und bevor die Wache den Empfang bestätigt. Zu erfassen sind die Zeit bis zur Quittung, fehlende oder doppelte Meldungen und das Alter der zuletzt bestätigten Fassung. Hält ein mobiles Endgerät beim Zugriff auf den Server der Wache über dieselben Verbindungen die Frist ein, geht der Reichweitengewinn auf das Netz zurück. Ob die Inferenz vor Ort stattfinden muss, bleibt dann offen.

\FloatBarrier\section{Rechenhardware und Modellleistung}\label{de-sec:hardware}

\subsection{Wie viele Aufgaben muss der Server bewältigen?}\label{de-sec:energie0}

Eine Statusmeldung beansprucht den Server anders als ein Lagebericht, der mehrere Dokumente auswertet. In unserem angenommenen Beispiel erhält der Server von 100 Fahrzeugbesatzungen je nach Lastprofil insgesamt 0,667, 1,444 oder 3,667 neue Textaufgaben pro Sekunde. Für Tonaufnahmen und Einzelbilder sind eigene Ressourcen vorgesehen~\cite{de-ProjectArchive}. Bei einer Zielauslastung von 65\,\% muss der Server im mittleren Profil \(1{,}444/0{,}65\approx2{,}22\) Aufgaben pro Sekunde abschlie\ss{}en können, also rund 133 pro Minute. Im höchsten Profil sind es 5,64 Aufgaben pro Sekunde.

Für jedes Profil spielen wir im geplanten Versuch dieselben Anfragen der Einsatzkräfte und zeitgesteuerten Dienstplanänderungen einmal mit und einmal ohne parallele Softwareentwicklung durch. Ein- und Ausgabelängen, Zahl gleichzeitiger Anfragen, Softwareversionen und Leistungsgrenze bleiben gleich. Eine Transaktion zählt erst, wenn der Zieldienst sie angenommen hat. Der Server kann noch Fragen beantworten, während Dienstplanänderungen in der Warteschlange stehen. Wir erfassen die bisherige Wartezeit der offenen Anfragen je Dienst, das 95.~Perzentil der Zeit bis zur abschlie\ss{}enden Bestätigung, Zeitüberschreitungen, sachliche Fehler und den Energiebedarf je korrektem und fristgerechtem Abschluss. Die Prüfung umfasst den Kaltstart und den Betrieb im thermischen Gleichgewicht.

\subsection{Serverkapazität und Speicherbedarf der Modelle}\label{de-sec:silicon}

Für Konzept~A sehen wir einen Supermicro AS-8126GS-NB3RT mit HGX B300 vor (acht Höheneinheiten, 119~kg). Die sechs Netzteile arbeiten in einer \(3+3\)-Konfiguration und sind je nach Eingangsspannung für bis zu 6,6~kW pro Netzteil ausgelegt~\cite{de-SupermicroAMD,de-ProjectArchive}. Messwerte zur mittleren und maximalen Leistungsaufnahme liegen noch nicht vor. Wir modellieren zwei getrennte Betriebsfälle. Für die Wärmebilanz halten wir eine angenommene IT-Spitzenlast von 15~kW konstant. Für die Umschaltung auf Batteriebetrieb begrenzen wir die IT-Last bereits vor dem Wechsel auf 5~kW (Abschnitte~\ref{de-sec:energie3} und~\ref{de-sec:energie4}).

\begin{table}[!htbp]\centering\small
\caption{Rechenplattformen für dieselben Einsatzaufgaben. Für den GPU-Speicher sind Nennwerte angegeben. Nur für das B200-Vergleichssystem liegt hier eine Angabe zur maximalen Leistungsaufnahme des Gesamtsystems vor.}\label{de-tab:accelerators}
\begin{tabularx}{\linewidth}{@{}L{.31\linewidth}L{.22\linewidth}Y@{}}
\toprule
\textbf{System} & \textbf{GPU-Speicher} & \textbf{Prüffrage}\\
\midrule
Supermicro HGX B300~\cite{de-SupermicroAMD,de-NVIDIAHGX} & \(8\times288\)~GB, zusammen 2\,304~GB & Reicht der Speicher für das Referenzmodell und parallele Anfragen bei der im Fahrzeug geltenden Leistungsgrenze?\\
\addlinespace
NVIDIA DGX B200~\cite{de-DGXB200} & 8 GPUs, zusammen 1\,440~GB & Müssen Daten ausgelagert werden? Wie nah liegt die Leistungsaufnahme am Maximum von 14,3~kW?\\
\bottomrule
\end{tabularx}
\end{table}

Für beide Plattformen in Tabelle~\ref{de-tab:accelerators} verwenden wir als Referenz GLM-5.3 mit nativen BF16/F32-Gewichten und einem BF16-Cache für Schlüssel und Werte (KV-Cache). Der Checkpoint-Index weist allein für die Gewichte 1,507~TB aus~\cite{de-GLMCheckpoint}. Das ist mehr als die für das B200-System angegebenen 1,440~TB, jeweils in dezimalen Einheiten. NVIDIA gibt 288~GB pro B300 an. In den technischen Daten des Servers findet sich auch ein Wert von 270~GB~\cite{de-NVIDIAHGX,de-SupermicroAMD}. Für die Vorauswahl rechnen wir mit dem Nennwert von 288~GB. Vor dem Einsatz ist zu prüfen, wie viele Bytes sich auf jeder GPU tatsächlich zuweisen lassen. Die Aufteilung der Gewichte, die Zwischentensoren und der Cache für gleichzeitige Anfragen bestimmen den Spitzenbedarf. Zunächst soll derselbe Checkpoint auf der Wache und in jedem Fahrzeug laufen, das den Server aufnehmen kann. Die Auslagerung in den Arbeitsspeicher des Hosts erfordert einen eigenen Versuch, da die Datenübertragung die Latenz erhöhen kann.

Für die Vorabversion von DeepSeek V4 Flash auf vier B300-GPUs dokumentiert SGLang zwei Profile. Im Profil für niedrige Latenz mit bis zu 16 gleichzeitigen Anfragen vergingen 0,360~s bis zum ersten Token, im ausgewogenen Profil mit bis zu 64 Anfragen waren es 1,317~s. Jede Anfrage umfasste 8\,192 Eingabe- und 1\,024 Ausgabetokens~\cite{de-SGLangData,de-DeepSeekFlash}. Modell und Rechengenauigkeit weichen von der GLM-Konfiguration ab. Zwei solche Instanzen im Fahrzeug würden sich Host, Lüfter und Leistungsbudget teilen. Ihr gemeinsamer Durchsatz ist gesondert zu messen.

Kimi K3.1 Pro erreicht im Artificial Analysis Intelligence Index v5.1.1 einen Wert von 43~Punkten. Bei DeepSeek V4.1 Flash stieg der Indexwert auf der höchsten Reasoning-Stufe von 31~Punkten für Version 1017 auf 40 für Version 1214~\cite{de-AAOpenNow}. Mistral 5 Nano liegt drei Punkte hinter Mistral 5 Flash und benötigt für die Gewichte rund ein Viertel des Speichers (Tabelle~\ref{de-tab:openweight-screen}).

Aus einer Benchmark-Rangliste lässt sich nur bedingt ableiten, wie gut ein Modell Aufgaben von Feuerwehr und Rettungsdienst bewältigt. Im separat ausgewiesenen \emph{Healthcare \& Medical Index} von Artificial Analysis erreichte NVIDIA Nemotron~3.5 Super~VL 20~Punkte und GPT~OSS~120B auf der Reasoning-Stufe \emph{high} 6~Punkte~\cite{de-AAHealthcarePair}. In wenigen explorativen Versuchen antwortete GPT~OSS~120B bei manchen Aufgaben schneller als Nemotron und begründete seine Lösungen aus unserer Sicht schlüssiger. Das fiel uns bei der Dienstplanung und besonders bei notfallmedizinischen und feuerwehrtechnischen Fachfragen auf. Diese Beobachtungen geben Anlass zu einem kontrollierten Vergleich. Wir haben die Ergebnisse nicht statistisch ausgewertet.

\begin{table}[!htbp]\centering\small
\caption{Artificial Analysis Intelligence Index v5.1.1 und Speicherbedarf ausgewählter Modelle mit offenen Gewichten am 25.~Dezember 2026. GLM-5.3 und GPT~OSS~120B dienen dem Speichervergleich.}\label{de-tab:openweight-screen}
\setlength{\tabcolsep}{4pt}
\begin{tabularx}{\linewidth}{@{}Yrlrrr@{}}
\toprule
\textbf{Modell} & \textbf{Index} & \textbf{Format} & \textbf{Dateien (GB)} & \textbf{B300} & \textbf{RAM (TB)}\\
\midrule
Kimi K3.1 Pro & 43 & MXFP4 gemischt & 1\,561,3 & 6 & 1,64\\
DeepSeek V4.1 Flash 1214 & 40 & FP4/FP8 gemischt & 510,3 & 2 & 0,58\\
Mistral 5 Flash Preview & 37 & MXFP4 gemischt & 258,3 & 1 & 0,33\\
Amazon Ergo & 35 & MXFP4 gemischt & 626,1 & 3 & 0,70\\
Mistral 5 Nano Preview & 34 & MXFP4 gemischt & 63,29 & 1 & 0,14\\
Tencent Hy4 & 32 & BF16/F32 & 1\,548,9 & 6 & 1,62\\
\midrule
GLM-5.3 & --- & BF16/F32 & 1\,506,7 & 6 & 1,58\\
GPT~OSS~120B & --- & MXFP4 gemischt & 65,25 & 1 & 0,14\\
\bottomrule
\end{tabularx}
\par\smallskip\raggedright\fontsize{8.5pt}{10.3pt}\selectfont
Wir summieren die Grö\ss{}en aller Safetensors-Dateien im Hauptverzeichnis einschlie\ss{}lich ihrer Dateiköpfe~\cite{de-WeightsKimiDec,de-Weights1214,de-WeightsMistral5,de-WeightsErgoDec,de-WeightsNano,de-WeightsHYDec,de-WeightsGLMDec,de-CityOSS120}. Für die Gewichte allein rechnen wir mit 288~GB je B300 und runden die Zahl der GPUs auf. Für den Arbeitsspeicher des Hosts setzen wir eine Kopie der Gewichte plus 64~GiB an und runden auf 0,01~TB (dezimal) auf.
\end{table}

Jeder Checkpoint für sich benötigt weniger Speicher, als acht B300-GPUs nominell bieten. Auch wenn ein Token nur einzelne Experten aktiviert, müssen alle zugänglich bleiben. Beim Laden können sich die Tensoren vergrö\ss{}ern. Eine direkte Übertragung an die GPUs kann den Speicherbedarf auf dem Host senken. Der maximale Speicherbedarf auf den GPUs und dem Host ist bei der vorgesehenen Kontextlänge zu messen.

Hy4 ist ein multimodales Sprachmodell von Tencent, das Texte und Bilder gemeinsam verarbeiten kann~\cite{de-WeightsHYDec}. Die vLLM-Anleitung veranschlagt dafür rund 1\,859~GB GPU-Speicher bei einer Checkpoint-Grö\ss{}e von 1\,549~GB. Für Kimi K3.1 Pro auf acht B300-GPUs senkt die veröffentlichte Konfiguration die Obergrenze des Schedulers wegen des begrenzten KV-Caches von 1\,024 auf 128 Sequenzen~\cite{de-RuntimeHy,de-KimiRuntimeDec}. Wie viele gleichzeitige Anfragen fristgerecht abgeschlossen werden, bleibt offen.

\subsection{Takt des Mastermind Pulse}\label{de-sec:openweights}

Der \emph{Pulse} ist ein regelmä\ss{}iges Zeitsignal, das einen Aufruf des Sprachmodells des Masterminds auslöst. So kann das Modell auch ohne neue Meldungen prüfen, ob Berichte überfällig sind. Tabelle~\ref{de-tab:kimi-pulse} vergleicht nacheinander bearbeitete Anfragen. Die Gewichtsdateien von Mistral 5 Nano allein sind kleiner als der nominelle Speicher einer B300. Im Geschwindigkeitstest verteilte SGLang das Modell auf vier B300-GPUs. Mit 256~Tokens waren die Antworten kürzer als im Test von GPT~OSS~120B auf einer B300.

\begin{table}[!htbp]\centering\small
\caption{Zeit je Antwort und geschätzte Antworten pro Minute bei jeweils einer aktiven Anfrage. Die Tokenzahlen geben die Länge von Eingabe und Ausgabe an. Dokumentenabrufe, Werkzeugaufrufe und Bestätigungen durch den empfangenden Dienst sind in den Raten nicht enthalten.}\label{de-tab:kimi-pulse}
\setlength{\tabcolsep}{4pt}
\begin{tabularx}{\linewidth}{@{}Ylrrr@{}}
\toprule
\textbf{Modell und Inferenzsystem} & \textbf{Hardware} & \textbf{Tokens} & \textbf{Zeit (s)} & \textbf{Antworten/min}\\
\midrule
Kimi K3, vLLM & \(8\times\) B300 & 128/128 & 1,27 & 47,3\\
Kimi K3, vLLM mit DSpark & \(8\times\) B300 & 128/128 & 0,69 & 87,5\\
Kimi K3.1 Pro, SGLang mit DFlash2 & \(8\times\) B300 & 128/128 & 1,10 & 54,5\\
GPT~OSS~120B, vLLM & \(1\times\) RTX PRO 6000 & 128/128 & 0,75 & 79,7\\
\midrule
Kimi K3, vLLM mit DSpark & \(8\times\) B300 & 8\,000/1\,000 & 5,30 & 11,3\\
GPT~OSS~120B, vLLM & \(1\times\) B300 & 1\,024/1\,024 & 2,95 & 20,3\\
Mistral 5 Nano Preview, SGLang & \(4\times\) B300 & 1\,024/256 & 0,68 & 88,7\\
\bottomrule
\end{tabularx}
\par\smallskip\raggedright\fontsize{8.5pt}{10.3pt}\selectfont
Bei 128 Ausgabetokens schätzen wir \(t=t_{\mathrm{first}}+127/r\) aus der Zeit bis zum ersten Token und der Dekodierrate \(r\) in Tokens/s~\cite{de-AetherixShort}. Für den längeren K3-Lauf nutzen wir die gemessene Latenz~\cite{de-KimiK3Long}. Aus dem Ausgabedurchsatz ergeben sich für GPT~OSS~120B \(1\,024/347\)~s~\cite{de-EverX120} und für Nano ohne NextN \(256/378{,}4\)~s~\cite{de-NanoSGLang}. Für die Antwortrate berechnen wir \(60/t\) und runden erst danach.
\end{table}

Bei sechs Pulsen pro Minute stehen je Durchlauf zehn Sekunden zur Verfügung. Im längeren K3-Lauf beanspruchte allein die Inferenz im Mittel 5,30 Sekunden. Für die Wahl des Takts ist das 95.~Perzentil der Zeit von der Aktivierung bis zum protokollierten Ergebnis bei der vorgesehenen Leistungsgrenze zu messen. Einzubeziehen sind Dokumentenabrufe, Werkzeugaufrufe und paralleler Einsatzdatenverkehr. Wir zählen, wie viele Vorgänge verspätet abgeschlossen und wie viele Taktimpulse zu einer einzigen ausstehenden Prüfung zusammengefasst werden~\cite{de-ProjectArchive}.

\subsection{Wann lohnt sich ein grö\ss{}eres Modell?}\label{de-sec:model-performance}

Übersieht ein kleineres lokales Modell wie GPT~OSS~20B eine Ausnahme in einer abgerufenen Vorschrift, lässt sich GPT~OSS~120B an denselben Textstellen prüfen. In einem Beispiel für selbstreflektierendes Schlussfolgern (Self-Reflective Chain-of-Thought, SRCoT) füllte GPT~OSS~120B zunächst zwei von acht Pflichtfeldern eines Berichts aus. Nach der Überarbeitung waren alle acht ausgefüllt. Eine im zitierten Datensatz enthaltene Kennung bezeichnete es weiterhin als fehlend~\cite{de-BroszioSRCoT}. Fachleute sollten die Antworten beider Modelle auf dieselben neuen Fälle bewerten, ohne zu wissen, welches Modell die jeweilige Antwort verfasst hat. Einzubeziehen sind auch Fälle, die das kleinere Modell gelöst hat. Prompt, Reihenfolge der Textstellen, Denkaufwand und Tokenbudget bleiben gleich. Zu erfassen sind behobene und neu entstandene Fehler, Prüfzeit, Latenz und Leistungsaufnahme. Erfüllt ein kleineres System dieselben Qualitäts- und Zeitvorgaben bei geringerer Leistungsaufnahme, ist neu zu prüfen, welche Fahrzeuge genug Strom liefern und die Wärme abführen können.

\FloatBarrier\section{Stromversorgung, Kühlung und Betrieb bei Ausfällen}\label{de-sec:power}

Wie lange das Fahrzeug der Variante~A am Einsatzort arbeiten kann, hängt vom Kraftstoffvorrat und von der Kühlleistung ab. Wir schätzen au\ss{}erdem ab, welche Leistung die Batterien für ein geordnetes Herunterfahren liefern müssten.

\subsection{Stromversorgung auf der Wache und im Einsatz}\label{de-sec:energie1}

Bei symmetrischer Drehstromlast beträgt die Wirkleistung \(P=\sqrt{3}\,U I\,\mathrm{PF}\). Dabei stehen \(U\) für die Spannung zwischen den Au\ss{}enleitern, \(I\) für den Strom je Au\ss{}enleiter und \(\mathrm{PF}\) für den Leistungsfaktor. Bei 400~V und einem angenommenen Leistungsfaktor von 0,95 stehen bei 16, 32 und 63~A rechnerisch 10,5, 21,1 bzw. 41,5~kW zur Verfügung.

Bei seiner maximalen Leistungsaufnahme von 14,3~kW würde der DGX B200 allein den 16-A-Anschluss überlasten. Bei 32~A blieben 6,8~kW für Kühlung, Netzwerktechnik, Datenspeicher, Ladevorgänge und weitere Verbraucher~\cite{de-DGXB200}. Auf jeder Wache wären die Lasten über eine volle Schicht im Netz- und Ersatzstrombetrieb zu messen. Dabei sind Anlaufvorgänge, das gleichzeitige Laden mehrerer Geräte und vorrangig zu versorgende Verbraucher einzubeziehen. Eine Fachkraft für Elektroplanung müsste den Anschluss, die Schutzma\ss{}nahmen und die Umschaltung zwischen den Stromquellen prüfen~\cite{de-BBKPower,de-ProjectArchive}.

Als Referenz für den Stromerzeuger auf dem Anhänger dient der Atlas Copco QAS~60 FD S5 mit 48~kW Dauerleistung bei wechselnder Last und 50~Hz. Laut Hersteller verbraucht er bei 24~kW stündlich 7,1~L Diesel und bei 36~kW 9,8~L~\cite{de-QAS60}. Die Lasten in Tabelle~\ref{de-tab:fuel} umfassen alle angeschlossenen Verbraucher. Der Kraftstoffbedarf des Zugfahrzeugs kommt hinzu.

\begin{table}[htbp]\centering\small
\caption{Zwei alternative Lastprofile für den Stromerzeuger auf dem Anhänger über jeweils 24~Stunden. Wir gehen von einem vollen Tank mit 220~L Nenninhalt aus. Die Restmenge schlie\ss{}t die Betriebsreserve und etwaigen nicht nutzbaren Kraftstoff ein.}\label{de-tab:fuel}
\begin{tabularx}{\linewidth}{@{}Y rrrr@{}}
\toprule
\textbf{Stunden bei 24 / 36 kW} & \textbf{Energie} & \textbf{Mittlere Last} & \textbf{Dieselverbrauch} & \textbf{Restmenge}\\
\midrule
16 / 8 & 672~kWh & 28~kW & 192~L & 28~L\\
6 / 18 & 792~kWh & 33~kW & 219~L & 1~L\\
\bottomrule
\end{tabularx}
\end{table}

Beim zweiten Lastprofil bliebe nur ein Liter Diesel übrig. Die Einsatzkräfte müssten daher noch vor Ablauf der 24~Stunden für Nachschub sorgen. Für die Funkmastanhänger rechnen wir in Abschnitt~\ref{de-sec:backhaul} gesondert.

\subsection{Wärmebilanz im Stand bei anhaltender Spitzenlast}\label{de-sec:energie3}

Für die stationäre Wärmebilanz halten wir die angenommene IT-Spitzenlast von 15~kW im Modell konstant. Die mittlere Last über eine Schicht ist unbekannt. Fast die gesamte aufgenommene elektrische Leistung wird zu Wärme. Die beiden Dachgeräte Dometic FJX7~3000 haben je 3~kW Nennkühlleistung. Mit den angenommenen 3,5~kW des separaten Au\ss{}enluftgeräts ergeben sich \(2\times3{,}0+3{,}5=9{,}5\)~kW. Selbst wenn alle drei Geräte diese Werte erreichen, fehlen allein für die Kühlung des Servers 5,5~kW~\cite{de-FreshJet,de-ProjectArchive}.

\begin{figure}[H]\centering
\includegraphics[width=.625\linewidth]{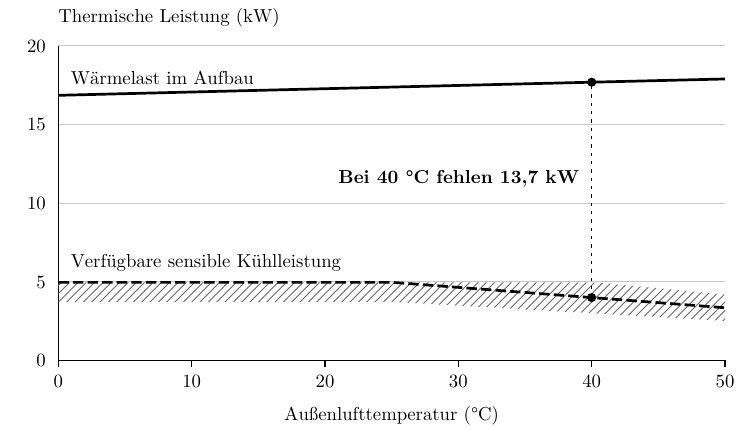}
\caption{Bei konstant 15~kW IT-Last reicht die Dachkühlung im Stand nicht aus. Die Schraffur zeigt, wie sich eine Änderung des Kühlleistungsfaktors um \(\pm25\,\%\) bei unveränderter Obergrenze für den Luftstrom auswirkt~\cite{de-ProjectArchive}.}
\label{de-fig:thermal-sweep}
\end{figure}

Für ein in der Sonne geparktes Fahrzeug nehmen wir 40~\textdegree{}C Au\ss{}entemperatur und eine Sonneneinstrahlung von 800~W/m\textsuperscript{2} an. Wir berücksichtigen nur die beiden Dachgeräte, weil die Stromversorgung des Au\ss{}enluftgeräts im Stand ungeklärt ist. Um innen 25~\textdegree{}C zu halten, müssten die Geräte 17,69~kW Wärme abführen. Davon entfallen 15~kW auf die IT, 2~kW auf Nebenverbraucher und 0,69~kW auf Lüfter und Umgebung. Wir setzen einen Kühlleistungsfaktor von 0,80, einen sensiblen Anteil an der Kühlleistung von 0,90 und einen Temperaturfaktor von 0,925 an. Zur Senkung der Lufttemperatur stehen damit \(6\times0{,}80\times0{,}90\times0{,}925\approx4{,}00\)~kW zur Verfügung. In diesem Szenario fehlen rechnerisch 13,69~kW Kühlleistung (Abb.~\ref{de-fig:thermal-sweep}).

Aus dieser stationären Rechnung lässt sich nicht ableiten, wie lange eine kurzzeitige Lastspitze tolerierbar wäre. Dazu müssten wir über eine ganze Schicht messen, wann und wie lange solche Spitzen auftreten, wie hoch die Last dazwischen ist und welche Temperaturen am Lufteinlass des Servers herrschen.

\subsection{Batteriereserve für Datensicherung und Abschaltung}\label{de-sec:energie4}

Für den Abschaltversuch in Tabelle~\ref{de-tab:reserve} begrenzen wir die IT-Leistung schon vor dem Stromausfall auf 5~kW. Netzwerk und Steuerung benötigen weitere 0,3~kW. Die Zusatzbatterie im Frontschrank (12~V, 105~Ah) müsste über einen Wechselrichter 30~Sekunden lang 5,3~kW liefern. Selbst ohne Umwandlungsverluste wären dafür bei 12~V etwa 442~A nötig. Aus der Nennkapazität allein lässt sich nicht ableiten, ob die Batterie diesen Strom liefern kann. Fiele der Strom während der angenommenen IT-Spitze aus, wären 15,3~kW erforderlich.

Für Server und Hilfsgeräte rechnen wir mit einem Batteriesatz, für die Kühlung mit einem zweiten. Jeder Satz umfasst einen LINK MAX und drei Instagrid ONE mit insgesamt 6,222~kWh. Ihre Nennleistung von \(3\times3{,}6=10{,}8\)~kW liegt unter der IT-Spitze von 15~kW~\cite{de-LinkMax,de-InstagridOne,de-ProjectArchive}. Instagrid erlaubt pro 400-V-Ausgang nur einen Verbraucher und untersagt Mehrfachsteckdosen~\cite{de-LinkMax}. Eine Elektrofachkraft müsste für jede Gruppe prüfen, ob eine zulässige Versorgung möglich ist. Der Versuch muss vom Einsatzbetrieb getrennt bleiben.

\begin{table}[!htbp]\centering\small
\caption{Geschätzter Leistungsbedarf beim Abschalten der Variante~A. Die Zulässigkeit der Anschlüsse ist noch offen.}\label{de-tab:reserve}
\begin{tabularx}{\linewidth}{@{}YlL{.245\linewidth}rr@{}}
\toprule
\textbf{Phase} & \textbf{Dauer} & \textbf{Stromquelle der IT} & \textbf{IT und Hilfsgeräte} & \textbf{Dachgeräte}\\
\midrule
Ausfall erkennen & 30~s & Zusatzbatterie & 5,3~kW & aus\\
Daten sichern und herunterfahren & 8~min & Externer Satz für den Server & 3,5~kW & bis 3,358~kW\\
Nachkühlen & 2~min & Externer Satz für den Server & 0,5~kW & bis 3,358~kW\\
\bottomrule
\end{tabularx}
\end{table}

In den ersten 30~Sekunden müsste die Zusatzbatterie 0,044~kWh abgeben. Anschlie\ss{}end rechnen wir für den Server acht Minuten lang mit 3~kW und für Netzwerk, Steuerung und Lüfter zehn Minuten lang mit 0,5~kW. Für jedes Dachgerät setzen wir die im Handbuch angegebene Obergrenze von 7,3~A für den Nennstrom im Kühlbetrieb an. Bei 230~V und einem Leistungsfaktor von eins nähmen beide Geräte zusammen bis zu \(2\times230\times7{,}3=3\,358\)~W auf~\cite{de-FreshJet}. IT und Hilfsgeräte benötigen rechnerisch 0,483~kWh, die Kühlung bis zu 0,560~kWh. Der Selbsttest des LINK MAX beim Start dauert etwa zwölf Sekunden~\cite{de-LinkMax}. Dies ist bei der Prüfung von Leistung, unterbrechungsfreier Umschaltung und Kühlung zu berücksichtigen.

\clearpage\section{Wie sich der Entwurf prüfen lässt}\label{de-sec:evaluation}

Wir schlagen vor, die Erprobung eines solchen Systems auf der Wache zu beginnen. Entscheidend ist der Anteil aller erteilten Aufträge, bei denen die vorgesehene Person rechtzeitig ein korrektes und hinreichend belegtes Ergebnis erhält. Verlorene Anfragen, Zeitüberschreitungen und abgebrochene Durchläufe zählen zur Gesamtzahl. Noch bevor die Gruppen die Fälle kennen, vereinbaren sie Fristen, zulässige Datenverluste und Kriterien für schwerwiegende Fehler. Übungen im deutschen Bevölkerungsschutz zeigen, wie sich die Arbeit von Organisationen anhand fiktiver Ereignisse prüfen lässt~\cite{de-LUEKEX,de-BSI2004}.

\subsection{Autonomie und Entscheidungsqualität}\label{de-sec:automation-evaluation}

Alle Gruppen erhalten dieselbe lokal gespeicherte Karte, dieselben Dokumente, Personaldaten und Meldungen mit Zeitstempeln. Ein Zeitstempel widerspricht den übrigen Angaben. Eine Korrektur trifft erst nach dem ersten Entwurf ein. In der ersten Variante arbeiten die Gruppen mit Formularen, einer Suchfunktion und einem regelbasierten Dienstplaner. In der zweiten erhalten sie zusätzlich einen KI-Entwurf mit Verweisen auf die zugrunde liegenden Meldungen. In der dritten läuft im Hintergrund auch die Softwareentwicklung. Arbeitslast und Leistungsgrenze bleiben gegenüber der zweiten Variante gleich.

Die Reihenfolge der drei Varianten wechselt zwischen den Gruppen. Jeder Durchlauf nutzt einen zuvor unbekannten Fall mit vergleichbarem Schwierigkeitsgrad. Zwei erfahrene Fachleute zählen unabhängig voneinander und möglichst ohne Kenntnis der jeweiligen Variante unbelegte Aussagen, übersehene Korrekturen, unbesetzte Dienste und Entscheidungen au\ss{}erhalb des Mandats. Wir erfassen, wie viel Zeit die Prüfung und Korrektur des Entwurfs bis zur endgültigen Übergabe beanspruchen. Bei unvollständigen Angaben kann eine Rückfrage die richtige Reaktion sein. Die Ankunft einer Einheit ohne Bestätigung zu melden, bleibt auch bei sofortiger Antwort ein Fehler.

Von insgesamt \(N>0\) beauftragten Arbeitsabläufen dürfen nach den vereinbarten Regeln \(E\) automatisiert werden. Davon schlie\ss{}t das System \(C\) korrekt, fristgerecht und ohne ungeplante Eingriffe ab. Daraus berechnen wir die beiden Anteile
\[
 A_{\text{zulässig}}=C/E,\qquad A_{\mathrm{gesamt}}=C/N .
\]
Sind von 20 Arbeitsabläufen 18 für die Automatisierung zugelassen und gelingen alle 18 wie vorgesehen, entspricht das 100\,\% der zugelassenen und 90\,\% aller Arbeitsabläufe. Muss ein Techniker einen Dienstplan korrigieren, sinken die Anteile auf \(17/18\) und \(17/20\). Ist kein Fall zugelassen, bleibt der erste Anteil undefiniert. Zusammen mit den Anteilen sind Ausschlüsse, Fälle ohne Entscheidung und die Gründe für Eingriffe offenzulegen. Ein am Ende korrektes Ergebnis kann stundenlange manuelle Nacharbeit verdecken.

\subsection{Wiederanlauf ohne externe Verbindung}\label{de-sec:dgm1}

Auf einem isolierten Testsystem vergleichen wir drei Verfahren zur Datensicherung. Das erste legt Sicherungspunkte in festen Abständen an. Das zweite folgt einer festen Regel, die offene Aufgaben und verbleibende Energie berücksichtigt. Beim dritten fordert der Agent Sicherungspunkte an. Alle drei Verfahren arbeiten mit denselben Daten, derselben Software und demselben Energiebudget. Wir unterbrechen den Betrieb jeweils zu denselben, vorab nicht bekannt gegebenen Zeitpunkten im Leerlauf, während der Bearbeitung von Aufträgen und beim Schreiben einer Sicherung. Ein separates Gerät protokolliert die Reihenfolge der Eingaben und die Bestätigungen, die an den Endgeräten tatsächlich angezeigt wurden~\cite{de-NISTContingency}.

In einer gesonderten Versuchsvariante unterbrechen wir die Stromversorgung des lokalen Rechners, unmittelbar nachdem die Besatzung des Rettungsdienstes die Übergabe bestätigt hat (Ereignis~E12 im fiktiven Ablauf). Nach dem Neustart spielen wir die Bestätigung erneut ein, noch bevor die externe Verbindung wieder steht. Im ursprünglichen Ablauf trifft die zweite Bestätigung erst nach der Wiederverbindung ein. Die Übergabe darf nur einmal zählen. Die Anfrage der Feuerwehr bleibt vor Ort offen, bis die Ablehnung eintrifft. Ein Gerät mit dem alten Dienstplan muss anzeigen, dass es die aktuelle Einteilung nicht überprüfen kann. Wir erfassen die Zeit bis zur ersten richtigen Antwort, verlorene Bestätigungen, Doppelbelegungen und den Energiebedarf je Sicherungspunkt. In einem gesonderten Kontrollversuch stoppen wir das System absichtlich. Jeder Neustart ohne ausdrücklichen Auftrag gilt dann als Fehler.

\subsection{Welche Frist kann der mobile Server einhalten?}\label{de-sec:methodik0}

In der Übung rei\ss{}t die Verbindung in Minute~8 ab und steht ab Minute~15 wieder zur Verfügung. Während dieser sieben Minuten brauchen die Einsatzkräfte vor Ort einen nutzbaren Datenstand. Für einen gesonderten, längeren Ausfall nehmen wir an, dass die Führungsstelle innerhalb von 60~Minuten einen geprüften Lagebericht benötigt. Der Bericht muss die jüngste Korrektur, ihre Quelle und die noch offenen Fragen benennen.

Wir messen die Zeit von der Anforderung bis zu dem Zeitpunkt, an dem der Empfänger das Ergebnis nutzen kann. Wenn die Schritte nacheinander erfolgen, beträgt die Gesamtzeit für die mobile Variante
\[
 T_{\mathrm{mobil}} = t_{\text{Ausrücken}} + t_{\mathrm{Fahrt}} +
 t_{\mathrm{Aufbau}} + t_{\text{Prüfung}} .
\]
Wir veranschlagen 10~Minuten bis zum Ausrücken, 25 für die Fahrt, 15 für die Stromversorgung und den Verbindungsaufbau sowie 7 für die Prüfung der Daten, die Erstellung des Berichts und seine Übergabe. Das ergibt 57~Minuten. Vier Minuten mehr Fahrzeit würden die Frist überschreiten. Bei parallelen Arbeiten zählt die tatsächlich verstrichene Zeit. Ein bereits vor Ort stationiertes Fahrzeug wäre ein eigener Vergleichsfall.

In diesem Beispiel bietet der mobile Server nur dann einen Vorteil, wenn er als einziger innerhalb von 60~Minuten einen korrekten, aktuellen Lagebericht liefert. Wir prüfen, wie das Fahrzeug die jüngste Korrektur erhalten hat und ob sie auf demselben Weg auch ein tragbares Gerät hätte erreichen können. Reicht eine Kopie der Meldung aus, zeigt der Versuch den Nutzen des Datentransports. Um den Nutzen der Rechenleistung vor Ort zu prüfen, wiederholen wir den Versuch mit gleichem Zugriff auf die Korrektur und einer Aufgabe, die das tragbare Gerät allein nicht rechtzeitig abschlie\ss{}en kann.

\subsection{Meldung einer Verletzung bei Netzausfall}\label{de-sec:injury-reporting}

Aus dem Fall Bernau ergibt sich ein zweiter Vergleich im Feld. Während die Bevölkerung die Leitstelle nur schwer erreicht, muss eine Klinik unter Umständen neu eintreffende Patienten an andere Häuser verweisen. In der Übung betrachten wir sowohl ein normales als auch ein erhöhtes Patientenaufkommen. Planungshilfen berücksichtigen zusätzliche Patienten bei längeren Ausfällen. Die Ergebnisse von Beobachtungsstudien hängen davon ab, welche weiteren Gefahren gleichzeitig auftreten~\cite{de-BBKHospitalOutage,de-SheridanOutages}. Die Berichte aus Bernau enthalten keine Verletztenzahlen~\cite{de-BernauUpdates,de-BernauRBB}.

Wir vergleichen eine besetzte Feuerwache, eine Meldestelle im Wohnviertel und mehrere über Funkmastanhänger verbundene Anlaufstellen. Bei den verteilten Anlaufstellen verwenden wir zunächst an jedem Standort einfache Endgeräte und ein Meldebuch, danach die Silent Engine. Personaleinsatz, Einsatzorte und Übertragungsweg zur Leitstelle bleiben gleich. Wir zählen jeden Vorfall, auch wenn Betroffene keine Meldestelle erreichen, und messen die Zeit bis zur Eingangsbestätigung durch die Leitstelle einschlie\ss{}lich der Wege- und Wartezeiten der Bevölkerung. Umleitungen von Patienten an andere Kliniken erfassen wir gesondert. Nach Ausfall eines Funkrelais wiederholen wir den Versuch. So lässt sich der Nutzen zusätzlicher Anlaufstellen vom Beitrag der Software trennen.

\FloatBarrier\section{Limitationen}\label{de-sec:limits}

Das von uns untersuchte fiktive Einsatzbeispiel erlaubt keine Aussagen über die Zuverlässigkeit, die Akzeptanz bei den Einsatzkräften oder die Entscheidungsqualität im Vergleich zum Menschen. Für eine vollautonome Umsetzung des vorgeschlagenen Systems einschlie\ss{}lich der Softwareentwicklung nach dem Vorbild der Darwin Gödel Machine (DGM) liegen keine Erfahrungswerte aus dem Einsatzdienst vor. Auch das Fahrzeug kann von der Stromverteilung oder dem Funkzugang der Wache abhängen. Bei konstant 15~kW IT-Last reicht die geplante Kühlung der Variante~A nicht aus. Die zulässige Dauer einzelner Lastspitzen, die Nutzlastreserven und die Zulassungsfähigkeit des Fahrzeugs sind ungeklärt. Anlage~S1 veranschlagt für einen früheren Fahrzeugentwurf rund 1,07~Mio.~Euro einschlie\ss{}lich Umsatzsteuer und Reserve. Die überarbeiteten Varianten erfordern eigene Kalkulationen. Für den früheren Entwurf wurden einschlie\ss{}lich Kühlung 98\,480~kWh pro Jahr angesetzt. Bei einem Beispieltarif in Sachsen-Anhalt von 0,3555~Euro/kWh würde der Netzstrom rund 2\,188~Euro im Monat kosten, wenn die eigene Photovoltaikanlage 25\,\% des Bedarfs deckt. Ohne Photovoltaik wären es rund 2\,917~Euro. Die Kosten der Solarstromerzeugung, Grund- und Leistungspreise sowie Kraftstoff für das Aggregat sind darin nicht enthalten~\cite{de-HettstedtElectricity2026,de-SangerhausenBusinessTariffs}.

\clearpage\section{Fazit}\label{de-sec:conclusion}

Die Emergency Silent Engine soll es Feuerwehr, Rettungsdienst und Bevölkerungsschutz ermöglichen, auch dann zusammenzuarbeiten, wenn sie die Wache oder das Rechenzentrum nicht mehr erreichen. Innerhalb vereinbarter Grenzen könnte sie Aufträge bis zur bestätigten Übergabe selbstständig bearbeiten und fehlende Softwarefunktionen entwickeln. Ein separater Dienst dürfte diese Funktionen erst nach unabhängiger Prüfung freigeben. Ob beides unter Einsatzlast ohne ungeplante Eingriffe gelingt, bleibt offen. Nach einer Unterbrechung ist der Wiederanlauf erst gelungen, wenn die Einsatzkräfte mit der freigegebenen Software und dem zuletzt bestätigten Datenstand offene Aufgaben abschlie\ss{}en können. Ein mobiles Rechenzentrum bietet einen Vorteil, wenn es trotz Anfahrt und Aufbau als einzige der verglichenen Varianten rechtzeitig ein korrektes, aktuelles Ergebnis liefert. Schon auf der Wache lie\ss{}e sich prüfen, ob die Software die Einsatzkräfte entlastet und für welche Aufgaben ein tragbares Gerät allein genügt. Fällt das Rechenzentrum aus, könnten Einsatzkräfte über ein Ersatzsystem mit eigener Stromversorgung weiterhin auf bestätigte Meldungen, Aufträge und weitere Informationen zugreifen, ohne sie erneut erfassen zu müssen. Wenn eine solche Redundanz Verzögerungen bei der Alarmierung verringert, könnte sie Menschenleben schützen. Deshalb lohnt es sich zu prüfen, ob die Einsatzkräfte die Betroffenen dadurch früher erreichen.

\section*{Erklärungen}
\subsection*{Studiendesign und Datenverfügbarkeit}
Diese Designstudie stützt sich auf Projektunterlagen, veröffentlichte technische Daten und frühere Forschungsarbeiten. Die Begleitdateien enthalten den Gefährdungskatalog mit 112 Einträgen, einen fiktiven Ereignisablauf, die Daten zur abgebildeten Wärmebilanz, eine Zusammenfassung früherer Kostenannahmen (S1) und die Annahmen zum Funkrelaisnetz (S2). Der Ereignisablauf gibt die erwarteten Ergebnisse vor. Es wurden keine Daten verwendet, die Rückschlüsse auf die Identität von Patienten oder Beschäftigten erlauben.
\subsection*{Beiträge der Autoren}
Fabian Broszio konzipierte das Projekt, entwarf die Machbarkeitsstudie und leitete die KI-Forschung einschlie\ss{}lich der praktischen Arbeit mit gro\ss{}en Sprachmodellen und deren Erprobung. Broszio und Maximillian Schillinger entwickelten das Fahrzeugkonzept gemeinsam auf Grundlage von Schillingers Erfahrung im Fahrzeugbau. Schillinger erstellte die 3D-Modelle und beurteilte die technische Machbarkeit der vorgeschlagenen Hardware. Beide Autoren führten die Unterlagen zum Fahrzeugentwurf und das Material aus den Sprachmodelltests zusammen.
\subsection*{Finanzierung und Interessenkonflikte}
Die Autoren führten die Studie als unabhängige Forscher aus eigener Initiative und ohne externen Auftrag durch. Sie erklären, dass keine Interessenkonflikte bestehen.
\subsection*{Einsatz generativer KI}
Die Autoren nutzten GPT 6.2 Astra Ultra und GPT 6.3 Ultra von OpenAI als Hilfsmittel bei der Suche und Ordnung des Quellenmaterials, beim Formulieren einzelner Passagen, beim Erstellen von Abbildungen aus den Projektunterlagen und beim Prüfen von Berechnungen. KI unterstützte auch die Kürzung, die Übersetzung, die sprachliche Überarbeitung und die Prüfung der Literaturverweise. Die Verantwortung für das Manuskript liegt bei den Autoren.


\end{document}